\documentclass[twocolumn,twocolappendix,usenatbib]{aastex631}

\graphicspath{{./figures}}
\usepackage{float}
\usepackage[usenames,dvipsnames]{xcolor}

\newcommand{\yef}{y_{eff}}
\newcommand{\hi}{H\,{\sc i}}

\newcommand{\oh}{12+log(O/H)}
\newcommand{\mhi}{\rm log(M_{HI}/M_\odot)}
\newcommand{\mhistar}{\rm log(M_{HI}/M_\star)}
\newcommand{\fg}{f_{gas}}
\newcommand{\mstar}{\rm log(M_\star/M_\odot)}
\newcommand{\W}{\ensuremath{\lambda}} 

\shorttitle{XMP}
\shortauthors{Breneman}

\usepackage{hyperref}
\usepackage{amsmath}
\AtBeginDocument{}%
\AtBeginDocument{}%
\AtBeginDocument{}%

\begin{document}

\title{The Metal-Poor Fundamental Metallicity Relation: Exploring the Role of Star Formation Rate and Gas Content}
\author[0009-0005-8590-0829]{Joseph A. Breneman}
\affiliation{Rutgers University, Department of Physics and Astronomy, 136 Frelinghuysen Road, Piscataway, NJ 08854, USA}
\author[0000-0002-8809-4608]{Kaelee Parker}
\affiliation{University of Utah, Department of Physics and Astronomy, 115 S 1400 E, Salt Lake City, UT 84112, USA}
\affiliation{Department of Astronomy, The University of Texas at Austin, 2515 Speedway, Stop C1400, Austin, TX 78712, USA}
\affiliation{Cosmic Frontier Center, The University of Texas at Austin, Austin, TX 78712, USA}
\author[0000-0001-5538-2614]{Kristen B. W. McQuinn}
\affiliation{Rutgers University, Department of Physics and Astronomy, 136 Frelinghuysen Road, Piscataway, NJ 08854, USA}
\affiliation{Space Telescope Science Institute, 3700 San Martin Drive, Baltimore, MD 21218, USA.}
\author[0000-0002-4153-053X]{Danielle A. Berg}
\affiliation{Department of Astronomy, The University of Texas at Austin, 2515 Speedway, Stop C1400, Austin, TX 78712, USA}
\affiliation{Cosmic Frontier Center, The University of Texas at Austin, Austin, TX 78712, USA}
\author[0000-0002-1998-5677]{Maya Debski}
\affiliation{Department of Astronomy, The University of Texas at Austin, 2515 Speedway, Stop C1400, Austin, TX 78712, USA}
\author[0000-0003-4270-5968]{Nika Jurlin}
\affiliation{Department of Astronomy, The University of Texas at Austin, 2515 Speedway, Stop C1400, Austin, TX 78712, USA}
\author[0000-0002-8518-6638]{Michelle Berg}
\affiliation{Department of Astronomy, The University of Texas at Austin, 2515 Speedway, Stop C1400, Austin, TX 78712, USA}
\author[0000-0002-7892-396X]{Andrew J. Baker}
\affiliation{Rutgers University, Department of Physics and Astronomy, 136 Frelinghuysen Road, Piscataway, NJ 08854, USA}
\affiliation{Department of Physics and Astronomy, University of the Western Cape, Robert Sobukwe Road, Bellville 7535, South Africa}
\author[0000-0002-8815-536X]{Alexander Menchaca}
\affiliation{New Mexico State University, Department of Astronomy, 1320 Frenger Mall, Las Cruces, NM 88003, USA}
\affiliation{Department of Astronomy, The University of Texas at Austin, 2515 Speedway, Stop C1400, Austin, TX 78712, USA}

\begin{abstract}
The luminosity- and stellar mass-metallicity relations (LZR and MZR, respectively) are well-established scaling relations where higher luminosity and stellar mass correlate with chemical maturity. However, observational and systematic uncertainties cannot account for the scatter found in galaxies lying along the MZR. Historically, the intrinsic scatter on the MZR for high-mass galaxies ($\mstar\gtrsim9.0$) has been linked to a secondary dependence of metallicity on star formation rate (SFR), coined the fundamental metallicity relation (FMR). More recent studies have found the gas content of a galaxy, rather than SFR, is better at reducing the scatter on the MZR, signifying a more fundamental relation between metallicity and HI-mass (\hi FMR). However, previous work mainly focused on higher-mass galaxies, leaving the FMR and \hi FMR in the low-mass ($\mstar\lesssim9.0$), metal-poor regime underexplored. Here, we examine the LZR, MZR, FMR, and \hi FMR in the low-mass, metal-poor regime and investigate the correlation between stellar mass, luminosity, SFR, HI gas mass, and gas-phase oxygen abundance (determined using the ‘direct’ method) in a sample of 187 nearby ($z\le0.1$) galaxies, based on new observations and values from the literature. We find that extremely metal-poor (XMP; $\rm \oh\le7.35$) galaxies exhibit a large scatter on the LZR and MZR. We also observe an anti-correlation between gas-mass fraction and metallicity, resulting in XMP galaxies also being extremely gas rich. We find moderate support for the \hi FMR, and weak support for the FMR. For XMP galaxies, we find systems with $\mstar\lesssim9.5$ and $\mhi>7.0$ are likely experiencing dilution, causing them to deviate from the MZR.
\end{abstract}


\section{Introduction}
\label{sec:intro}
Internal processes in galaxies, such as star formation (SF) and stellar-feedback driven galactic winds, and external processes, such as gas accretion and interactions with neighboring systems, play important roles in galactic chemical evolution. These roles can be quantified by investigating relationships between galaxy properties, namely, stellar mass, luminosity and gas-phase metallicity (\oh). The luminosity- and stellar mass-metallicity relations (LZR and MZR, respectively) show that metallicity increases proportionally with a system's luminosity and log of its stellar mass, providing important insight on the chemical evolution pathways galaxies travel \citep{lequeux1979,skillman1989,tremonti2004,lee2006a,ekta2010,berg2012,yates2020}.

Historically, the LZR for low-mass field dIrr galaxies has exhibited a tight correlation between a system's absolute luminosity ($M_{X}; \ X=\mathrm{spectral \ band}$) and its gas-phase oxygen abundance. Previous studies have found this relation to cover over $5$ orders of magnitude ($-18 \lesssim M_B \lesssim -12$) and over $1$ dex in metallicity ($\rm 7.4 \lesssim \oh \lesssim 8.6$) \citep{skillman1989,berg2012,jimmy2015}. Similarly, the MZR also displays a strong correlation between gas-phase oxygen abundance and a system's stellar mass, covering a somewhat larger spread in \oh\ ($\sim 2$ dex) than the LZR, and spanning $\sim 4$ dex in stellar mass ($5.5 \lesssim \mstar \lesssim 9.5$) \citep{lee2006,zahid2012,berg2012,andrews2013,jimmy2015,thuan2016,curti2020,yates2020,scholte2026}. Low-mass field dIrr galaxies that agree with the LZR and the MZR are thought to follow well-regulated chemical evolution pathways dominated by secular processes: inefficient SF coupled with galactic winds that expel a majority of stellar yields through outflows.

However, the origins of these scaling relations are not fully understood \citep{delosreyes2015,mcquinn2026b}, and the mechanisms responsible for regulating the scatter on the MZR are not well-established in the low-mass ($\mstar \le 9.5$), extremely metal-poor (XMP; $\rm \oh \le 7.35$) regime. Multiple mechanisms are thought to contribute to the scatter found in galaxies along the LZR and MZR, including internal (stellar feedback, bursty SF), and external (accretion of metal-poor gas, interactions with other systems) processes that either expel enriched gas, or dilute/strip gas-phase abundances \cite[e.g.,][]{strickland2009,ekta2010,filho2013,mcquinn2015,sanchez2016,chisholm2018,hsyu2017,mcquinn2019,mcquinn2020}. \citet{peeples2009} studied metal-poor outliers from the MZR at higher-mass ($\mstar \gtrsim 9.5$), finding them to have a high specific SFR (sSFR), and attributing their low metallicity to dilution from interactions and inflows. \citet{ekta2010} came to a similar conclusion investigating local metal-poor dIrr galaxies, finding that interactions promoted better mixing and more efficient SF. In contrast, \citet{romano2023} found evidence supporting gas regulation through outflows, finding outflows to have a shorter gas depletion time than SF, and expelling between $40\%$ to $90\%$ of atomic gas into the IGM before it can be converted into stars.

Exploring the source of intrinsic scatter in the MZR has revealed an observed secondary dependence on SFR \citep{ellison2008}. \citet{mannucci2010} investigated this dependence in a sample of high-mass SDSS galaxies and found a strong correlation between a system's metallicity, stellar mass, and SFR with no signs of evolution over the redshift range $z=0$ to $2.5$; these authors used these three variables to define a surface in 3D space known as the fundamental metallicity relation (FMR). The FMR shows a correlation between lower metallicity and higher SFR within a fixed stellar mass bin, with a $1\sigma$ scatter of $\sim 0.05$ dex. Multiple studies have noted similar correlations in galaxies in the local universe \citep{yates2012,andrews2013,laralopez2013,cresci2019,curti2020,sanders2021}, and have proposed that SF is proportional to the accretion rate of infalling gas, resulting in internal and external processes being in equilibrium with SFR.

However, the FMR may be a tracer for a more intrinsic relation between mass, metallicity, and gas content \citep{hughes2013,bothwell2013,jimmy2015}. Indeed, \citet{bothwell2013} found that the strong correlation between stellar mass, metallicity, and \hi\ content (termed the \hi FMR) held over a larger range in stellar mass than the FMR. \citet{jimmy2015,brown2018} corroborated these findings, concluding that the deviations in the MZR more strongly correlated with \hi\ mass than with SFR. 

Neither the FMR or the \hi FMR have been well-studied in the XMP regime. Beyond being extremely metal-poor, XMP galaxies exhibit other extreme characteristics that make them excellent laboratories for investigating the interplay between gas content, SF, and the resulting chemical composition of the ISM. Most known XMP galaxies are extremely gas-rich \citep{filho2013,filho2015}; \citet{thuan2016} measured a mean gas-mass fraction\footnote{Gas-mass fraction $\equiv \fg = \, $M$_{\rm gas}/($M$_{\rm gas} + $M$_\star)$, where $\rm M_{gas} = 1.4 \times M_{HI}$ to account for the mass of helium.} $\sim 30 \%$ higher than the average for field dIrr systems \citep[$\left\langle \fg \right\rangle_{\rm dIrr} \sim 0.60$;][]{geha2006}. Similarly, \citet{breneman2025} found the gas-mass fraction for nearby XMP galaxies to be $25\%$ higher than average. Most XMP galaxies also appear as extreme outliers on the LZR and MZR. Recent studies found a large scatter when investigating the position of XMP systems on these relations \cite[e.g.,][]{mcquinn2020,breneman2025}. Currently, the majority of known XMP galaxies disagree with the LZR and MZR, and also cover a large parameter space as outliers, spanning approximately 10 magnitudes in luminosity, $\sim 4.5$ dex in stellar mass, over only $0.38$ dex in metallicity \citep[$\rm 6.97 \le \oh \le 7.35$;][]{breneman2025}. These extreme features can help differentiate between internal and external contributions to the chemical composition of the ISM over a very focused metallicity range, and give insight on chemical evolution pathways.

Previous studies have found evidence for a threshold stellar mass ($\mstar \lesssim 9.0$), below which SF, inflow, and outflow efficiencies invert from those observed in high-mass systems \citep{bradford2015,maddox2015,scholte2024}. Massive galaxies ($\mstar \gtrsim 9.0$) are known to be efficient at SF, but are not efficient at accreting or expelling gas from their disks \citep{catinella2018}. Conversely, low-mass galaxies are suspected of being efficient at accreting and expelling gas from their ISM, but inefficient at forming stars \citep{scholte2024}. Comparing gas content and SF in XMP galaxies can provide insight on how these efficiencies impact chemical evolution pathways in the lowest mass regime.

Here, we aim to further investigate the secondary dependence of the MZR by exploring the SF and \hi\ content in a sample of galaxies based on measurements from the literature, and supplemented with measurements based on new observations. This sample covers $\sim 1.4$ dex in metallicity ($\rm 6.97 \le \oh \le 8.38$), 10 magnitudes in luminosity ($\rm -18.4 \le M_{B} \le -9.1$), $\sim 4.3$ dex in stellar mass ($\rm 5.32 \le \mstar \le 9.4$), $\sim 4.2$ dex in \hi\ mass ($\rm 5.9 \le \mhi \le 10.29$), and $\sim 5$ dex in SFR ($\rm -4.6 \le log(SFR) \le 0.3$). 

The paper is organized as follows. In \autoref{sec:gal_samp} we describe the galaxy sample, and how specific properties were determined. In \autoref{sec:obs} we present the recently obtained optical spectroscopic observations from the \textit{Harlan J. Smith Telescope} (HJST) and L-band observations from the \textit{Green Bank Telescope} (GBT), and discuss the data reduction and property measurement process. In \autoref{sec:analy} we discuss the analysis of the sample, investigating scaling relations using parametric and non-parametric methods. In \autoref{sec:dis} we discuss the implications of our results and what chemical evolution pathways are viable for galaxies in our sample. Finally, in \autoref{sec:con} we summarize our conclusions.

\section{Galaxy Sample}
\label{sec:gal_samp}
We compiled a sample of nearby dIrr field galaxies from the literature with the necessary measurements for investigating the LZR, MZR, FMR, and \hi FMR in the low-mass, metal-poor regime. We start with the sample of low-mass dIrr systems compiled by \citet{breneman2025}, which is primarily comprised of dIrr field galaxies\footnote{We define a field galaxy as a low-mass system that may be isolated or interacting with systems of similar mass; however, it is not a satellite system, nor does it belong to a cluster or group.}, including 54 XMP galaxies. We expand that sample by adding 39 additional galaxies from the literature, drawing from 10 different studies \citep{brown2008,ekta2010,haurberg2015,berg2016,berg2019,yang2017,hsyu2018,izotov2019,lin2023,mcquinn2026}; see \autoref{tab:dwarf_gals}. Our fundamental criteria for including a system is having a redshift of $z < 0.1$ and a robust measurement of the gas-phase oxygen abundance using the temperature sensitive direct (or $T_e$) method. We chose the direct method as a requirement because it is more accurate than empirical strong line methods and enables robust comparison of the gas-phase abundances across the sample \citep{kunth2000,izotov2006}.

To investigate the FMR and \hi FMR, we also need SF rates (SFRs) and \hi-mass estimates. While many of the original studies that reported oxygen abundances also reported luminosity, distance, and/or stellar mass, most of them did not report SFR or \hi-mass values required for our analysis. We therefore performed an exhaustive search of the literature to obtain the requisite measurements which completed the necessary information for 146 galaxies. 

For systems which lacked SFR and \hi-mass estimates in the literature, we also obtained new spectroscopic observations in the optical and L-band. We targeted galaxies that helped to increase the covering fraction of our sample in the LZR and MZR. We describe how these systems were chosen, and detail the observations, data reduction, and measured properties in \autoref{sec:obs}. Combining the new measurements with values from the literature resulted in a comprehensive set of property values for the full sample of 187 galaxies; see \autoref{ssec:meas_prop_val}. 

Finally, we updated a number of values reported in \citet{breneman2025}. These updates ensure we are using the most robust measurements from the literature and that all properties for an individual galaxy use the same adopted distance.

\subsection{Galaxy Sample Properties}
\label{ssec:meas_prop_val}
Here, we describe the specific properties for the sample including how  distance, stellar mass, \hi-mass, and SFR values were determined or adopted.

\subsubsection{Distances}
A majority of distances were taken from the literature (see references in \autoref{tab:dwarf_gals}). Where distances were unavailable, we determined them using the Extragalactic Distance Database NAM \citep{shaya2017} or \textit{Cosmicflows} Distance-Velocity (D-V) Calculator\footnote{http://edd.ifa.hawaii.edu/NAMcalculator/} \citep[CF4;][]{kourkchi2020}. We calculate the Galactic standard of rest velocities ($\rm v_{gsr}$) for these systems using \autoref{eq:v_gsr} from \citet{vandermarel2012}, where $\rm v_{helio}$ is the heliocentric velocity of the system measured from a spectroscopic redshift, and $l$ and $b$ are the galactic latitude and longitude parameters, respectively.
\begin{equation}
\label{eq:v_gsr}
\begin{split}
    \rm v_{gsr} = v_{helio} & \rm + 11.1 [cos(\textit{l})  cos(\textit{b})] \\
                            & \rm + 251 [sin(\textit{l}) cos(\textit{b})] + 7.25 [sin(\textit{b})]
\end{split}
\end{equation}
For galaxies with $\rm v_{gsr} \lesssim 2500 \, km \, s^{-1}$ we used the NAM to estimate distance; for higher velocities, we used a \textit{Cosmicflows} D-V calculator. 

As many of the properties are dependent on the distance to a galaxy, we took extra care to adopt the most robust distance possible and worked to re-derive properties for each galaxy using a consistent distance. This was important given that some studies reported properties, notably stellar mass and luminosities, without also reporting the adopted distance. We used distances based on standard candle methods when available, and calculated distances for galaxies with $\rm v_{gsr} < 2500 \, km \, s^{-1}$, or the \textit{Cosmicflows} D-V approach for galaxies with a higher $\rm v_{gsr}$.

\subsubsection{Stellar Mass}
\label{sssec:mstar}
A majority of stellar masses ($98$) were adopted from the same study that metallicity measurements were acquired (see references in \autoref{tab:dwarf_gals}). Stellar masses for 85 galaxies were adopted from elsewhere in the literature. 44 were taken from \citet{tranin2026}, where they used mass-light-color relations of SDSS and WISE photometry to estimate stellar masses. 19 were taken from \citet{karachentsev2013a, karachentsev2018, karachentsev2021}, where mass-to-light ratios were used in the K-band for stellar mass estimates. 22 stellar masses were taken from various studies using SED fitting software, mass-to-light ratios, and SF histories \cite[][ see references in \autoref{tab:dwarf_gals}]{annibali2013,cook2014,chang2015,hsyu2018,izotov2018,schruba2018,leroy2019,galliano2021,berg2022,reefe2023,ohlson2024,gimeez_alcazar2026}. To ensure the stellar masses pulled from these disparate sources are not introducing a bias relative to the MZR established by \citet{berg2012} for local galaxies, we compared stellar mass values reported in these studies with those reported in \citet{berg2012} for systems that overlapped. We found an average offset of only $0.17$ dex, which is within the $1 \sigma$ dispersion of the MZR reported in \citet{berg2012}. 

Note, however, that stellar masses derived from SED modeling methods can differ from values derived based on mass-to-light estimates. \citet{sorba2015, sorba2018} found that spectral energy distribution (SED) fitting, and the mass-to-light ($\rm M_\star/L$) ratios they calibrate can underestimate stellar masses by up to $25\%$ for star forming galaxies with a higher sSFR ($\rm sSFR \ge 0.1 \ Gyr^{-1}$). We found a negligible increase in the scatter for metal-poor systems when we explored how much outshining is underestimating the stellar mass in the metal-poor galaxies in our sample (where $\rm \left\langle sSFR \right\rangle > 0.1 \ Gyr^{-1}$).

\subsubsection{HI Data}
\label{sssec:hi_data}
Integrated \hi\ 21cm fluxes ($\rm S_{HI}$) were pulled from various surveys. We searched the ALFALFA, All Digital \ion{H}{1}, and HIPASS catalogs \citep[][respectively]{haynes2018,courtois2009,meyer2004} for integrated 21cm line measurements using {\tt astroquery} \citep{astroquery} with a search radius of $1\arcmin$ around the central R.A.\ and Decl.\ coordinates for each system. Query results were verified by cross-checking the optical component at each sky location, or by cross-referencing the coordinates with known galaxies in the LEDA database \citep{makarov2014}. We used a wide ($1 \arcmin$) search radius due to the large beam size on the instruments used for the \hi\ detections (Beam widths: Arecibo ALFALFA: $3\arcmin$; HI Parkes (HIPASS): $6\arcmin$ (per pointing); GBT: $9\arcmin$); previous studies found that optical component coordinate offsets of $30 \arcsec$ from \hi\ detection pointing were not uncommon \citep{cheng2025,mitrasinovic2025}. Only 6 of the systems in our sample have an optical component offset $ >30 \arcsec$. 

\hi\ masses were calculated based on integrated 21cm fluxes ($\rm S_{HI}$). We used distances and $\rm S_{HI}$ values from \autoref{tab:dwarf_gals} to calculate the \hi\ mass using the equation from \citet{haynes2018}:
\begin{equation}
\label{eq:hi_mass}
   \rm \frac{M_{HI}}{M_\odot} = 2.356 \times 10^5 \, D^2 \,S_{HI}
\end{equation}
Where D is the distance in Mpc. \hi-masses are listed in \autoref{tab:dwarf_gals}. If $\rm S_{HI}$ fluxes were not published, we adopted 21cm-derived \hi-masses where reported.

\subsubsection{SFR data}
Integrated $\rm H\alpha$ fluxes were pulled from multiple catalogs. We again utilized {\tt astroquery} to search \textit{VizieR Catalogs} on the Strasbourg astronomical Data Center (CDS) \citep{vizier}, and cross-referenced the coordinates for verification \cite[][for a complete list, see references in \autoref{tab:dwarf_gals}]{kennicutt2008,walter2008,lee2009,shim2013,karachentsev2013b}. After obtaining $\rm H\alpha$-fluxes we calculated L(H$\alpha$) values using distances from \autoref{tab:dwarf_gals}. We then calculated the SF rates using the equation from \citet{kennicutt1998}:
\begin{equation} \label{eq:SFR}
    \mathrm{SFR} = 7.9 \times 10^{-42} \times \mathrm{L(H}\alpha)
\end{equation}
where L(H$\alpha$) is in units of $\rm erg \, s^{-1}$ and SFR is in $\mathrm{M}_\odot/\mathrm{yr}$. SFR values are listed in \autoref{tab:dwarf_gals}. If H$\alpha$ fluxes were not published, we adopted H$\alpha$-derived SFRs where reported.

\startlongtable
\begin{deluxetable*}{lcccccccccc}
\setlength{\tabcolsep}{3.5pt}
\tablecaption{Properties of Galaxies \label{tab:dwarf_gals}}
\tablewidth{0pt}
\tablehead{
\colhead{Galaxy} & 
\colhead{J2000 RA} & 
\colhead{J2000 Dec} & 
\colhead{M$_{B,g}$} & 
\colhead{log} & 
\colhead{log} & 
\colhead{log} & 
\colhead{Dist} & 
\colhead{12+log} & 
\colhead{Category} & 
\colhead{Ref.} \\ 
\colhead{Name} & 
\colhead{(deg)} & 
\colhead{(deg)} & 
\colhead{(mag)} & 
\colhead{($\rm \frac{M_\star}{M_{\odot}}$)} & 
\colhead{($\rm \frac{M_{HI}}{M_{\odot}}$)} & 
\colhead{($\rm \frac{M_\odot}{yr}$)} & 
\colhead{(Mpc)} & 
\colhead{(O/H)} & 
\colhead{} & 
\colhead{} \\
\colhead{(1)} & 
\colhead{(2)} & 
\colhead{(3)} & 
\colhead{(4)} & 
\colhead{(5)} & 
\colhead{(6)} & 
\colhead{(7)} & 
\colhead{(8)} & 
\colhead{(9)} & 
\colhead{(10)} & 
\colhead{(11)} }
\startdata
WLM & 0.49387 & -15.45756 & -13.50$\pm$0.05 & 7.19$\pm$0.34 & 7.84 & -2.72 & 0.98 & 7.77$\pm$0.1 & LVL & 1;20;52 \\
J0006+2413 & 1.704 & 24.21859 & -14.63$_g\pm$0.08 & 7.60 & 10.29 & \nodata & 156.6 & 7.25 & XMP & 7 \\
NGC 55 & 3.72333 & -39.19667 & -18.2$\pm$0.11 & 9.30$\pm$0.35 & \nodata & -0.50 & 2.11 & 8.05$\pm$0.1 & LVL & 1 \\
UM 240 & 6.28083 & 0.31278 & -16.10 & 8.63 & 7.79$\pm$0.36 & -1.49 & 46.5 & 7.89$\pm$0.08 & void & 9;36 \\
UM 40 & 7.11083 & 5.00444 & -16.30 & 8.82 & 8.88$\pm$0.04 & \nodata & 20.8 & 7.97$\pm$0.1 & void & 9 \\
UM 38 & 7.21458 & 3.48972 & -15.70 & 8.14 & 8.52$\pm$0.05 & \nodata & 21.1 & 7.95$\pm$0.05 & void & 9;31 \\
J0029-0025 & 7.45625 & -0.42775 & -13.86$_g\pm$0.06 & 6.88 & 8.77$\pm$0.10 & -2.79 & 63.80 & 7.25 & XMP & 7;26 \\
UGC 300 & 7.51708 & 3.51306 & -15.80 & 7.99 & 8.69$\pm$0.04 & \nodata & 20.8 & 7.80$\pm$0.03 & void & 9 \\
J0041-01b & 10.42958 & -1.98833 & -15.50 & \nodata & 8.85 & \nodata & 28.6 & 7.68$\pm$0.11 & void & 9 \\
J0042+3247 & 10.63904 & 32.78917 & -17.40$_g\pm$0.08 & 8.0 & \nodata & \nodata & 702.95 & 7.22 & XMP & 7 \\
. & . & . & . & . & . & . & . & . & . & . \\
. & . & . & . & . & . & . & . & . & . & . \\
: & : & : & : & : & : & : & : & : & : & : \\
\enddata
\tablecomments{Column 1 is the galaxy name. Column 2 and Column 3 report the R.A. and the Decl.\ (J2000), respectively. Column 4 is the luminosity in absolute $B$- or $g$-band magnitudes (subscripts of $g$ indicate absolute $g$-band mag). Column 5 is log of the stellar mass. Column 6 is log of the \mbox{\ion{H}{1}} gas mass. Column 7 is log of the star formation rate in units of M$_\odot$ yr$^{-1}$. Column 8 is the distance, given in units of Mpc. Column 9 is the gas-phase oxygen abundance measurement, determined using the `direct' method. Column 10 is the respective group that we have put the galaxy into for the purposes of this study (LVL, void, XMP, or field galaxy; see \autoref{sec:gal_samp}). Please see the References for details in column 11 (Ref.). \\
A majority of the values in \autoref{tab:dwarf_gals} are taken from the first source cited in Column 11. When additional values for a system are added, those citations are listed after the first reference in Column 11; the References for \autoref{tab:dwarf_gals} reflect what specific values are obtained from the corresponding citation.\\
The first 10 entries for \autoref{tab:dwarf_gals} are shown here. \autoref{tab:dwarf_gals} in its entirety is published in machine-readable format in the online journal.}
\tablerefs{(1) \citet{berg2012}; (2) \citet{ekta2010}; (3) \citet{guseva2015}; (4) \citet{guseva2017}; (5) \citet{hsyu2018}; (6) \citet{izotov2018}; (7) \citet{izotov2019}; (8) \citet{izotov2021}; (9) \citet{kniazev2018}; (10) \citet{kojima2020}; (11) \citet{kreckel2015}; (12) \citet{mcquinn2015}; (13) \citet{mcquinn2020}; (14) \citet{pustilnik2016}; (15) \citet{pustilnik2021}; (16) \citet{yang2017}; (17) \citet{annibali2013}: Stellar mass; (18) \citet{aver2022}: O/H, N/O; (19) \citet{bajaja1994}: \mbox{\ion{H}{1}}; (20) \citet{barnes2004}: \mbox{\ion{H}{1}}; (21) \citet{berg2022}: Dist; (22) \citet{cattorini2023}: Dist; (23) \citet{chang2015}: Stellar mass; (24) \citet{cook2014}: M$_B$, Stellar Mass; (25) \citet{courtois2009}: \mbox{\ion{H}{1}}; (26) \citet{dalya2018}: Dist, Abs. mag; (27) \citet{dominguez2022}: Stellar mass; (28) \citet{douglass2018}: N/O; (29) \citet{durbala2020}: Stellar mass; (30) \citet{filho2013}: \mbox{\ion{H}{1}}; (31) \citet{haynes2018}: \mbox{\ion{H}{1}}; (32) \citet{hogg2007}: \mbox{\ion{H}{1}}; (33) \citet{huchtmeier1986}: \mbox{\ion{H}{1}}; (34) \citet{izotov1998}: N/O; (35) \citet{karachentsev2004}: \mbox{\ion{H}{1}}; (36) \citet{karachentsev2013a}: Abs. mag; (37) \citet{kreckel2011a}: Dist.; (38) \citet{lelli2012}: \mbox{\ion{H}{1}}; (39) \citet{lelli2014}: Dist.; (40) \citet{pustilnik2013}: \mbox{\ion{H}{1}}; (41) \citet{pustilnik2020a}: \mbox{\ion{H}{1}}; (42) \citet{rots1980}: \mbox{\ion{H}{1}}; (43) \citet{sabbi2018}: Dist.; (44) \citet{schneider2016}; (45) \citet{skillman1993}: N/O; (46) \citet{smoker2000}: \mbox{\ion{H}{1}}; (47) \citet{springob2005}: \mbox{\ion{H}{1}}; (48) \citet{thuan2016}: \mbox{\ion{H}{1}}; (49) \citet{thuan2022}: \mbox{\ion{H}{1}}; (50) \citet{trujillo2020}: Stellar mass; (51) \citet{tully2009}: \mbox{\ion{H}{1}}; (52) \citet{tully2013}: Dist.; (53) \citet{vandriel2016}: \mbox{\ion{H}{1}}; (54) \citet{yu2022}: \mbox{\ion{H}{1}}}
\label{tab:dwarf_gals}
\end{deluxetable*}

\section{Observations and Data Reduction}
\label{sec:obs}
We obtained new spectroscopic observations for a subset of galaxies. Specifically, we targeted systems that were not previously observed in the L-band or lacked optical spectra. For these targets, we obtained L-band (21cm line) spectra using the GBT at the Green Bank Observatory, and optical spectra covering (H$\alpha$) emission using the HJST at the McDonald Observatory. We then reduced and measured the observational data to determine \hi-masses and SFRs from detected 21cm and H$\alpha$ emission lines.

\subsection{GBT}
\subsubsection{GBT Targets}
\label{ssec:GBT_samp}
\begin{figure*}[!htb]
\epsscale{1.15}
\hspace*{-1.cm}
\plotone{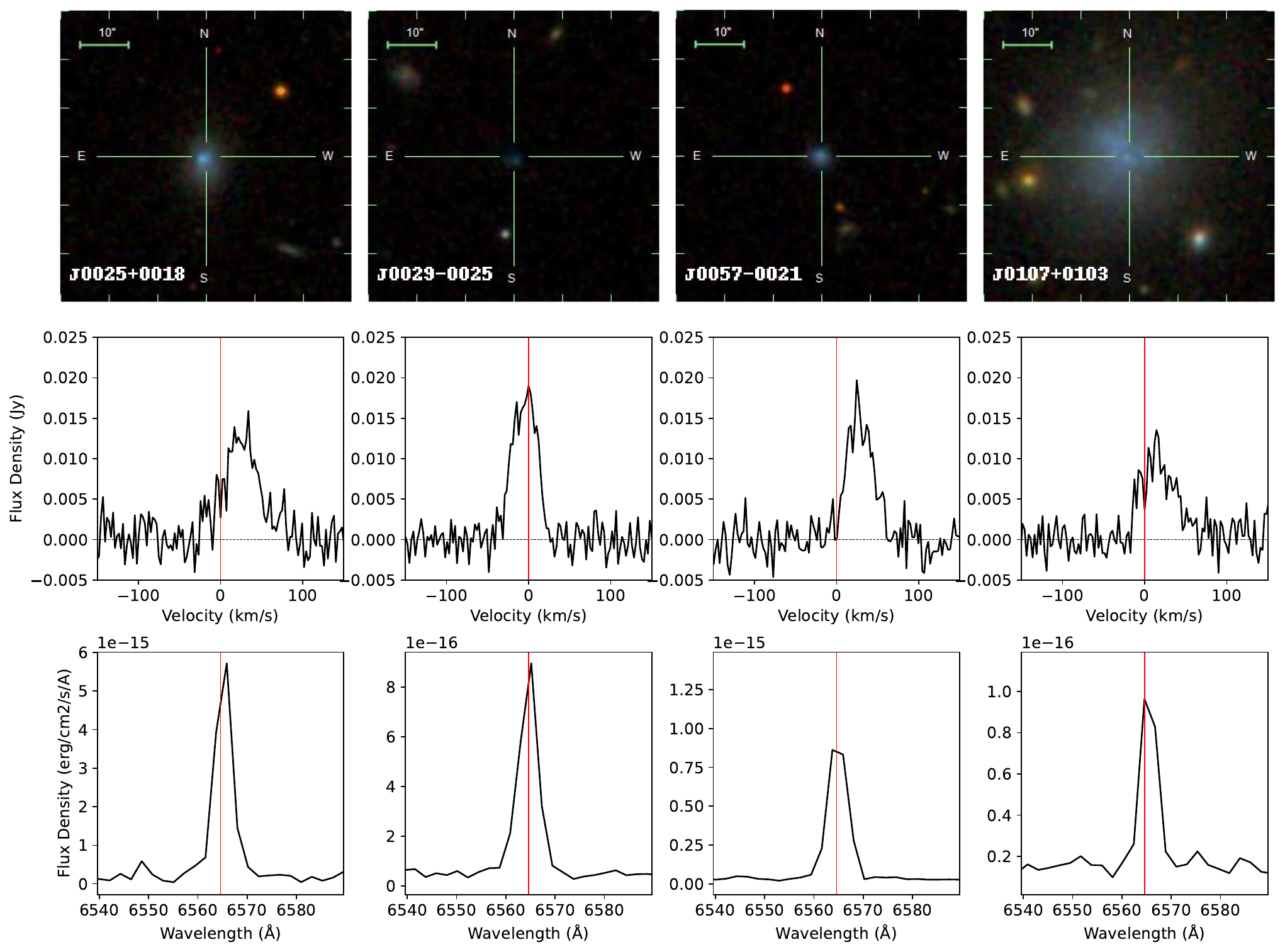}
\caption{Optical images and spectroscopic data of 4 GBT and HJST targets that are representative of the data. \textit{First row}: Optical images from the SDSS DR16 catalog \citep{ahumada2020}. \textit{Second row}: Reduced and averaged GBT L-band spectra of \hi-21cm emission from the galaxy pictured in the first row of the relative column. Spectra is uniformly smoothed to $\rm 3.03 \ km \, s^{-1}$, with red line indicating barycentric restframe velocity. \textit{Third row}: Reduced optical spectra of H$\alpha$ emission from the galaxy pictured in the first row of the relative column. Spectra is uniformly smoothed to $1.5 \AA$, with red lines indicating the central wavelength of the emissions line measurement.}
\label{fig:SDSS_gbt_images}
\end{figure*}

For GBT observations, we targeted galaxies that increased coverage of the parameter space. In practice this means that we selected systems that were nearly all offset from the LZR reported in \citet{berg2012}; the majority of targets also disagree with the MZR. The GBT targets include 20 galaxies that span 8 mags in absolute $g$-band luminosity ($\rm -18 < M_g < -10$), 0.78 dex in metallicity ($\rm 7.16 < 12+log(O/H) < 7.94$), and $\sim 3.5$ dex in stellar mass ($\rm 5.10 < log(M_\star/M_\odot) < 8.63$). All but 2 systems are from the SDSS catalog; J031144.15-134136.36 and J052237.37-225131.82 are sourced from the Dark Energy Survey \cite[DES;][]{abbott2018} and presented in \citet{lin2023}. \autoref{fig:SDSS_gbt_images} presents example optical imaging for 4 GBT targets in the first row, taken from SDSS DR16; the remaining GBT targets are presented in \autoref{app_sec:gbt}.

\subsubsection{GBT Observations}
We obtained the 21cm spectroscopic radio observations on the 100m single-dish Robert C. Byrd GBT from May 31st, 2023 through January 25th, 2024 (GBT22B-359; PI: McQuinn) with director discretionary time; total observing time was $36521.3$ seconds. \autoref{tab:gbt_targ_dat} presents observational data for our GBT targets. Each galaxy was observed in the L-band using a 21cm restframe frequency of 1420.40575 MHz. We used SDSS or DES spectral redshift to determine the central observing frequency for each target. Two separate spectral windows were centered on the observing frequency using different linear polarizations. We used position switching (On/Off) in $\rm 300 \, s$ intervals over a 23.44 MHz bandwidth separated into 8192 channels. We observed each system using the VEGAS backend Mode 21 and all 8 subbands. All systems were observed in the topocentric restframe and then shifted into a barycentric frame before spectral line measurements were performed. We achieved a spectral resolution of 2.681 kHz ($\rm \sim 0.606 \ km \ s^{-1}$), with a full width half max (FWHM) beamwidth of $8\arcmin.87$ at the 21cm line frequency. We found K-corrections to be negligible for all systems due to their low redshift.

\subsubsection{GBT Data Reduction and Measurements}
After GBT observations were completed, we reduced the data, and measured the desired 21cm emission (or determined robust $3 \sigma$ upper-limits for non-detections). All of the GBT spectra were reduced using the {\tt GBTIDL}\footnote{\url{https://gbtidl.nrao.edu/}} software package \citep{marganian2006}. We imported the spectral data from separate polarizations and subbands using the {\tt getps} procedure, which calibrates the gain curve with respect to the noise calibrating diode used during observing runs. 

To cull any effects from radio frequency interference (RFI), each scan integration was inspected and flagged for any narrowband or broadband RFI. Narrowband RFI was flagged in any channel with a flux value $> 5\sigma$ above or below the continuum average. Integrations flagged with broadband RFI were frequently the result of an intermittent GPS signal at $\rm \sim 1381 \ MHz$. The spectrum in these integrations were often not salvageable, resulting in the entire integration being discarded. Target J1034+1546 had the largest broadband interference, affecting the first polarization in most scans. 

After importing and flagging for RFI, the scans were averaged, scaled, and baseline subtracted. We scaled the averaged flux by $1.2$ to account for a 20\% offset in the noise calibrating diode, in accordance with \citet{goddy2020}. We then fit a polynomial to the baseline and subtracted the continuum. Many spectra required higher degree polynomials due to oscillations in the continuum; on average, a polynomial of degree 6 was used.

After averaging the scans and subtracting the continuum, we smoothed the spectra and inspected for detections. We achieved a spectral resolution of 14.305 kHz ($\rm 3.03 \ km \ s^{-1}$) by performing an initial boxcar smoothing over 5 channels. For 21cm lines identified at this resolution with a $> 4\sigma$ S/N detection, we performed a Gaussian fit and measured their integrated fluxes. If the $> 4\sigma$ detection threshold was not met, we continued smoothing until it was, or a maximum spectral resolution of $\rm \sim 60 \ km \ s^{-1}$ (approximately the average linewidth of the sample; $\rm \sim 260 \ kHz$) was reached. If no discernible line could be identified at the maximum resolution, we put strict $3\sigma$ upper-limits on these systems.

The second row in \autoref{fig:SDSS_gbt_images} shows the final reduced (smoothed, and baseline removed) spectra for 4 galaxies from our GBT target sample, adjusted to the barycentric frame of rest. The remaining spectra are presented in \autoref{app_sec:gbt}. We find the \hi-profiles presented in \autoref{fig:SDSS_gbt_images} to be representative of the sample: Gaussian in overall shape, and with a varying degree of broadness and intensity.

All but one (J011339+005228; discussed in \autoref{app_sec:gbt}) of our targets' 21cm profiles exhibit a characteristic Gaussian shape, indicative of low velocity dispersion and rotation speeds of the disk. There are 3 targets (J002507+001846; J031144-134136; J112349+205031) that were non-detections, for which upper-limits were calculated. Given the small optical sizes of the observed systems, and inferring an average \hi-to-optical size of $\sim 3$, all of our targets are well-contained within the large beamwidth of the GBT at 21cm; flux density beam corrections were not necessary for any of our targets \citep{thuan1981,thuan2016}. 

We also measured a central velocity and velocity dispersion. The full-width half-maximum (FWHM) for each system was determined from the Gaussian fit of the 21cm line, this fit was also used to measure a central velocity. The central velocity was used to calculate a spectral redshift for each system from the restframe 21cm frequency (1420.40575 MHz), from which a radial velocity ($\rm v_r$) was determined. Redshift, and $\rm v_r$ are reported in \autoref{tab:gbt_targ_dat}.

We looked for any possible interlopers in the sample within the beamwidth of the GBT at 21cm. We explored the SDSS and DES catalogs beyond the FWHM beamwidth ($\sim 9 \arcmin$) along the target line-of-sight due to the GBT beam response being sensitive down to $\sim -30$ dB \citep{spekkens2013}. We did not find any potential interlopers. We did detect 21cm line emission for UGC 4540 \cite[SDSS J084234.94+103505.4;][not in our sample]{ahumada2020} within the bandwidth of our J084236+103314 (J0842+1033) spectrum. However, the UGC 4540 emission does not blend with, nor disturb the continuum surrounding the J0842+1033 21cm emission.

After 21cm integrated line fluxes were measured, we determined \hi\ masses using distances from \autoref{tab:dwarf_gals} and \autoref{eq:hi_mass}. \autoref{tab:gbt_targ_dat} reports the \hi-masses calculated for our GBT targets.

\startlongtable
\begin{deluxetable*}{lcccccccc}
\setlength{\tabcolsep}{3.5pt}
\tablecaption{Overview of GBT \hi\ Data}
\tablewidth{0pt}
\tablehead{
\colhead{Galaxy} &
\colhead{Exp. Time} &
\colhead{$\rm S_{HI}$} &
\colhead{RMS} &
\colhead{FWHM} &
\colhead{$\rm v_{r}$} &
\colhead{log} &
\colhead{Redshift} \\
\colhead{(Name)} &
\colhead{(s)} &
\colhead{(Jy km s$^{-1}$)} &
\colhead{(mJy)} &
\colhead{(km s$^{-1}$)} &
\colhead{(km s$^{-1}$)} &
\colhead{($\rm \frac{M_{HI}}{M_{\odot}}$)} &
\colhead{(z)} \\
\colhead{(1)} &
\colhead{(2)} &
\colhead{(3)} &
\colhead{(4)} &
\colhead{(5)} &
\colhead{(6)} &
\colhead{(7)} &
\colhead{(8)}
}
\startdata
SDSS J002507.43+001845.7 & 1491.1 & $\ \> 0.12_u$ & 0.66 & 56.49 & \nodata & 7.79 & \nodata \\
SDSS J002949.49-002539.8 & 1469.2 & 0.58 & 2.82 & 90.06 & 4095.32 & 8.75 & 0.013840 \\
SDSS J005712.59-002157.6 & 1451.2 & 0.22 & 1.15 & 43.67 & 2758.99 & 7.94 & 0.009282 \\
SDSS J010746.43+010349.2 & 892.7 & 4.00 & 3.32 & 49.08 & 626.89 & 8.02 & 0.002094 \\
SDSS J011339.31+005226.8 & 2673.9 & 5.17 & 1.72 & \nodata & 1162.84 & 8.53 & 0.0038912 \\
DES J031144.15-134136.36 & 1411.6 & $\ \> 0.16_u$ & 0.59 & 56.49 & \nodata & 8.64 & \nodata \\
SDSS J031426.10-010846.2 & 1153.1 & 0.46 & 2.66 & 99.23 & 8028.91 & 9.23 & 0.027499 \\
DES J052237.37-225131.82 & 3846.8 & 0.12 & 0.08 & 50.33 & 9031.66 & 8.46 & 0.031040 \\
SDSS J083437.18+590535.9 & 3876.6 & 0.26 & 1.56 & 45.69 & 1425.99 & 7.45 & 0.004776 \\
SDSS J084236.57+103313.9 & 1491.1 & 2.12 & 2.58 & 56.80 & 3074.66 & 9.02 & 0.010355 \\
SDSS J085946.91+392305.6 & 1486.0 & 0.56 & 2.65 & 27.46 & 567.72 & 7.02 & 0.001896 \\
SDSS J095531.44+644250.0 & 1787.2 & 0.76 & 2.69 & 48.53 & 958.13 & 7.57 & 0.003204 \\
SDSS J095905.73+462650.4 & 1491.0 & 0.89 & 2.94 & 36.68 & 611.95 & 7.24 & 0.002044 \\
SDSS J103405.39+154650.1 & 1789.3 & 0.82 & 3.08 & 79.82 & 1217.84 & 7.78& 0.004076 \\
SDSS J104457.79+035313.1 & 1491.1 & 0.37 & 2.19 & 51.93 & 3802.58 & 8.48 & 0.012838 \\
SDSS J110909.53+200729.7 & 1507.0 & 0.34 & 2.26 & 43.34 & 1127.05 & 7.36 & 0.003771 \\
SDSS J111928.08+093544.2 & 1192.6 & 1.93 & 2.77 & 46.29 & 987.04 & 7.99 & 0.003301 \\
SDSS J112348.95+205031.3 & 3051.7 & $\ \> 0.10_u$ & 0.34 & 56.49 & \nodata & 8.74 & \nodata \\
SDSS J115754.18+563816.6 & 1481.1 & 0.81 & 2.44 & 39.53 & 405.95 & 7.17 & 0.001355 \\
SDSS J235437.27-000501.4 & 1487.1 & 0.52 & 2.75 & 41.78 & 2314.80 & 8.15 & 0.007776 \\
\enddata
\tablecomments{Columns are as follows: (1) galaxy name (catalog+coordinates); (2) exposure time in seconds; (3) integrated 21cm flux, a subscript $u$ on the flux indicates it is an upper-limit measurement; (4) root-mean-square of the spectrum; (5) full-width half-max of the Gaussian fit; (6) central velocity of the Gaussian fit; (7) log of the total atomic \hi\ mass; (8) spectral redshift.}
\label{tab:gbt_targ_dat}
\end{deluxetable*}

\subsection{HJST} 
\subsubsection{HJST Targets}
\label{ssec:HJST_samp}
We constructed our HJST target list using GBT targets and other XMP galaxies. The additional XMP galaxies had 21cm fluxes (or \hi-masses) reported elsewhere in the literature, but did not have H$\alpha$ fluxes or SFRs. The targeted galaxies span a similar range in metallicity, stellar mass, and luminosity that the GBT targets do. Our final HJST target list consists of 11 galaxies with six overlapping with the GBT target list.

\subsubsection{HJST Observations} \label{sub:HJST_obs}
We conducted optical integral-field unit (IFU) observations using the 2.7-m HJST and obtained H$\alpha$ spectra for our HJST targets using the Mitchell spectrograph \citep[formerly known as VIRUS-P;][]{hill2008}. The observations were performed during dark or gray time in June 2024, with an average seeing of $\sim$1.5–2$\arcsec$. Using the VP1-red grating, the observations have a wavelength coverage from $\sim$4750-7050$\rm \AA$ at a spectral resolution of 5.3$\rm \AA$. Typical on-source integrations were a total of $\sim$1.5~hr per galaxy, across three separate dithers and divided into 600~s sub-exposures in order to mitigate saturation and cosmic-ray effects; \autoref{tab:HJST_targ_dat} lists the specific observing time per target. Standard stars were observed multiple times per night for flux calibration. The fiber array's 1/3 fill factor permitted simultaneous sampling of the galaxy and surrounding sky regions, making it unnecessary to perform additional sky frames for the background subtraction.

\subsubsection{HJST Data Reduction and Measurements}
\label{ssec:HJST_reduce}
The HJST observations were reduced using the \texttt{Antigen}\footnote{https://github.com/maya-debski/Antigen} pipeline, which performs bias subtraction, fiber tracing, flat-fielding, wavelength calibration using arc lamp exposures, and sky subtraction using dedicated sky fibers. The resulting flux-calibrated fiber spectra were reconstructed into three-dimensional data cubes, allowing us to identify the spatial distribution of nebular emission and extract integrated spectra for each galaxy.

We constructed continuum-subtracted emission-line maps using spectral windows centered on H$\alpha$, H$\beta$, and [O III] $\lambda$5007. These maps were used to identify the locations of the star-forming regions and determine the centers of the extraction apertures. For each galaxy, we extracted an integrated spectrum using a circular aperture centered on the H$\alpha$ emission. We assessed the dependence of the recovered H$\alpha$ flux on aperture radius and selected an aperture that encompassed the detected nebular emission while minimizing contamination from residual background structure. Examples of the H$\alpha$ emission profiles from the integrated spectra for four galaxies from our sample are shown in the third row of \autoref{fig:SDSS_gbt_images}.

We measured H$\alpha$ and H$\beta$ emission-line fluxes by fitting Gaussian profiles to the continuum-subtracted spectra. The local stellar continuum was modeled using a first-order polynomial fitted to spectral regions surrounding each emission line, excluding the central line region. The integrated line fluxes were determined from the fitted Gaussian profiles. 
The uncertainties were estimated from the RMS of the continuum. For one galaxy (J2313+2935), H$\alpha$ was not detected and so our estimates for the flux and resulting SFR are 3$\sigma$ upper limits.

To correct for dust attenuation, we used the observed H$\alpha$/H$\beta$ Balmer decrement, assuming the \cite{cardelli1989} extinction law with R$_V$=3.1. For galaxies where the Balmer decrement could not be reliably measured from the HJST spectra, we adopted available measurements from archival spectroscopy when they were available. 

We calculated the H$\alpha$ luminosities using the literature distances (listed in \autoref{tab:dwarf_gals}) and, following the methods of \cite{kennicutt1998}, converted them to star formation rates using \autoref{eq:SFR}. The resulting H$\alpha$ fluxes and SFRs are reported in  \autoref{tab:HJST_targ_dat}. These measurements trace recent massive-star formation and we note that they are sensitive to the spatial coverage of the observations and the assumptions underlying the H$\alpha$-to-SFR conversion.

We also measured the H$\alpha$ lines of 18 galaxies from the sample using spectra provided in the SDSS DR16 catalog \citep{ahumada2020}, categorized as SDSS in \autoref{tab:HJST_targ_dat}. SFR measurements were calculated from these spectra for GBT targets, and XMP galaxies in the sample that were not observed with the HJST, and did not have measurements reported in the literature. These lines were dust corrected using the Balmer decrement and measured using the method described above.

\startlongtable
\begin{deluxetable*}{lr|cc|ccc}
\setlength{\tabcolsep}{3.5pt} 
\tablecaption{Overview of the HJST Targets, SDSS Data, and Calculated SFRs}
\tablewidth{0pt} 
\tablehead{
\colhead{Galaxy} & 
\colhead{Redshift} &
\colhead{Telescope} &
\colhead{Exp. Time} &
\colhead{$\rm E(B-V)$} & 
\colhead{$\rm F(H_\alpha)$} & 
\colhead{log SFR($\rm H_\alpha$)}
\\
\colhead{(Name)} & 
\colhead{($z$)} &
\colhead{(abbrv.)} & 
\colhead{(s)} & 
\colhead{(mag)} & 
\colhead{($\rm \times 10^{-16} \: erg \, s^{-1} \, cm^{-2}$)} & 
\colhead{($\rm M_\odot \, yr^{-1}$)} \\
\colhead{(1)} & 
\colhead{(2)} & 
\colhead{(3)} & 
\colhead{(4)} & 
\colhead{(5)} & 
\colhead{(6)} & 
\colhead{(7)} 
}
\startdata
J0859+3923 & 0.0019 & HJST & 2700 & \nodata & 51.1 $\pm$ 3.8 & -3.30 $\pm$ 0.05 \\ 
J0959+4626 & 0.0020 & HJST & 5400 & \nodata & 8.9 $\pm$ 3.2 & -3.9 $\pm$ 0.2 \\ 
J1034+1546 & 0.0041 & HJST & 900 & 0.01 & 20.0 $\pm$ 5.4 & -3.0 $\pm$ 0.1 \\ 
J1119+0935 & 0.0033 & HJST & 3600 & 0.04 & 11.1 $\pm$ 2.5 & -3.3 $\pm$ 0.1 \\ 
J1414-0208 & 0.0052 & HJST & 5400 & 0.06 & 79.9 $\pm$ 0.9 & -2.33 $\pm$ 0.01 \\ 
J1631+4426 & 0.0313 & HJST & 5400 & 0.19 & 11.1 $\pm$ 2.0 & -1.5 $\pm$ 0.1 \\ 
J1648+4840 & 0.0247 & HJST & 2700 & \nodata & 11.1 $\pm$ 0.2 & -1.89 $\pm$ 0.01 \\ 
J2104-0035 & 0.0047 & HJST & 5400 & 0.46 & 259.8 $\pm$ 1.3 & -1.82 $\pm$ 0.01 \\ 
J2313+2935 & 0.0467 & HJST & 2700 & \nodata & $<$0.85 & $<$-2.5 \\ 
J2354-0005 & 0.0077 & HJST & 4200 & \nodata & 51.1 $\pm$ 0.6 & -2.25 $\pm$ 0.01 \\ 
UGC 9128   & 0.0005 & HJST & 5400 & 0.00 & 84.4 $\pm$ 3.0 & -3.98 $\pm$ 0.02 \\
\hline
\hline
Leonessa   & 0.0017 & HET  & 28800 & 0.125 & 704.5 $\pm$ 0.1 & -1.77 $\pm$ 0.01 \\
\hline
\hline
J0029-0025 & 0.0141 & SDSS & 10200 & 0.143 & 4.9 $\pm$ 2.3 & -2.79 $\pm$ 0.20 \\
J0057-0021 & 0.0094 & SDSS & 2700 & 0.114 & 48.2 $\pm$ 0.5 & -2.11 $\pm$ 0.004 \\
J0113+0052 & 0.0038 & SDSS & 6300 & 0.000 & 21.6 $\pm$ 0.9 & -3.29 $\pm$ 0.02 \\
J0314-0108 & 0.0274 & SDSS & 3600 & 0.164 & 30.7 $\pm$ 0.7 & -1.39 $\pm$ 0.01 \\
J0834+5905 & 0.0048 & SDSS & 3603 & 0.029 & 22.5 $\pm$ 0.6 & -2.96 $\pm$ 0.01 \\
J0842+1033 & 0.0103 & SDSS & 3600 & 0.110 & 298.1 $\pm$ 1.2 & -1.16 $\pm$ 0.002 \\
J0911+3135 & 0.0025 & SDSS & 4500 & 0.179 & 31.3 $\pm$ 0.6 & -3.27 $\pm$ 0.01 \\
J0921+4038 & 0.0714 & SDSS & 3600 & 0.000 & 16.4 $\pm$ 2.0 & -0.80 $\pm$ 0.05 \\
J0926+3343 & 0.0018 & SDSS & 6600 & 0.551 & 2.40 $\pm$ 0.4 & -4.59 $\pm$ 0.08 \\
J0955+6442 & 0.0032 & SDSS & 6603 & 0.090 & 19.2 $\pm$ 0.3 & -3.34 $\pm$ 0.006 \\
J1044+0353 & 0.0129 & SDSS & 3906 & 0.067 & 1210.6 $\pm$ 2.6 & -0.53 $\pm$ 0.001 \\
J1109+2007 & 0.0038 & SDSS & 2523 & 0.041 & 43.5 $\pm$ 0.7 & -2.89 $\pm$ 0.01 \\
J1157+5638 & 0.0014 & SDSS & 3120 & 0.065 & 206.2 $\pm$ 0.7 & -2.80 $\pm$ 0.002 \\
J1206+5007 & 0.0514 & SDSS & 2700 & 0.098 & 27.9 $\pm$ 0.1 & -0.86 $\pm$ 0.002 \\
J1226+0952 & 0.0033 & SDSS & 2900 & 0.089 & 22.8 $\pm$ 0.6 & -3.25 $\pm$ 0.01 \\
J1258+1413 & 0.0007 & SDSS & 3000 & 0.098 & 68.4 $\pm$ 0.7 & -4.59 $\pm$ 0.004 \\
UGC 695    & 0.0022 & SDSS & 2200 & 0.222 & 52.7 $\pm$ 0.5 & -3.26 $\pm$ 0.004\\
UM 240     & 0.0109 & SDSS & 2700 & 0.168 & 158 $\pm$ 1.4 & -1.49 $\pm$ 0.004\\
\enddata
\tablecomments{Columns are as follows: (1) galaxy name; (2) redshift; (3) telescope used for the observations (where HJST observations are new while SDSS ones are archival); (4) total integration time in seconds; (5) dust extinction, measured from the Balmer decrement; (6) measured, dust-corrected H$\alpha$ flux; and (7) star formation rate (as calculated from Equation \ref{eq:SFR}).}
\label{tab:HJST_targ_dat}
\end{deluxetable*}

\section{Analysis}
\label{sec:analy}
Here, we explore correlation strengths between property values for galaxies in our sample, as well as present them on the LZR and MZR, and investigate the possible secondary dependence of SFR, sSFR, \hi-mass ($\rm \mhi$), and gas-richness ($\fg$) on each relation. To establish the strength of possible secondary dependencies of the LZR and MZR in our sample we first perform a non-parametric evaluation using a Spearman rank ($\rm \rho; \ p-value$). We then analyze the LZR, MZR, and secondary properties (SFR, sSFR, $\mhi$, and $\fg$) using curve-fitting software from the \texttt{SciPy} \citep{virtanen2020} python package. After which, we explore possible secondary dependencies by performing a parametric evaluation of the FMR and \hi FMR using SFR and \hi-mass to minimize the scatter on the MZR. Finally, we investigate and compare the variance ($\sigma^2$) in the 2D plane representation of the FMR and \hi FMR using principal component analysis (PCA).

\subsection{Non-parametric Correlations}
\label{ssec:spear}
The Spearman rank is a monotonic version of the Pearson correlation in that it can be used to rank the strength of a relationship between an independent and dependent variable, whether that relation is linear or not. This monotonic quality also allows us to drop assumptions for dependent and independent variables, making assignment of them arbitrary. However, Spearman correlations are limited to two-parameter comparisons \citep{boardman2026}, giving no direct way to determine correlations in a 3D parameter space. 
\begin{figure*}
\epsscale{1.2}
\hspace*{-1.cm}
\plotone{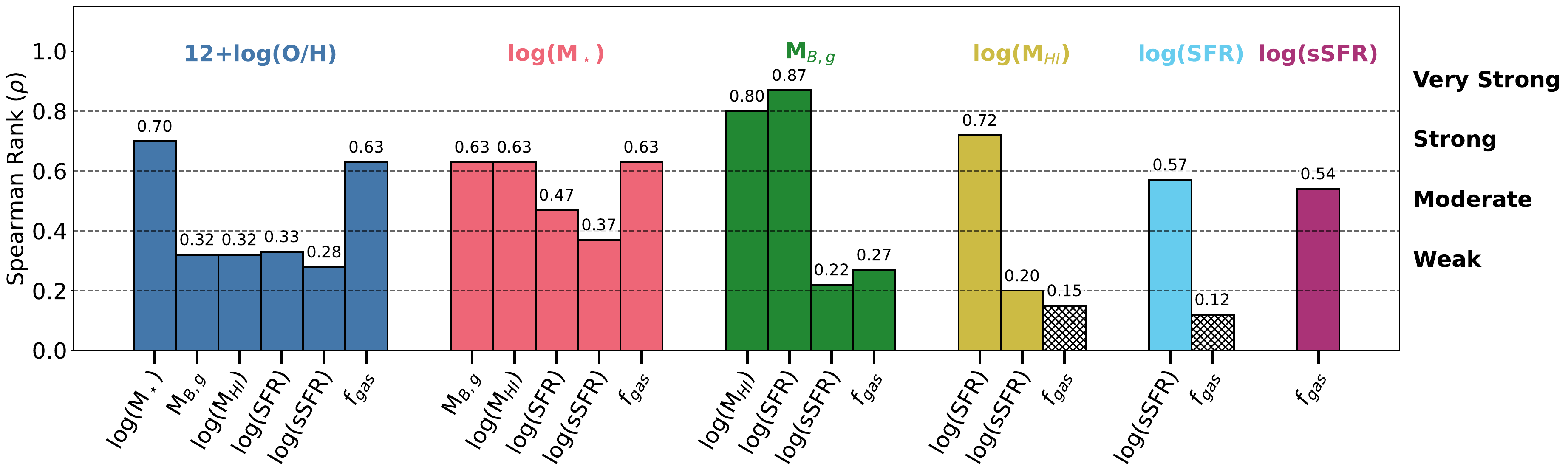}
\caption{The Spearman rank $\rho$ values for all of the properties in the sample. We check the rank of seven galactic property values. Starting from the left, the very first histogram group (blue) shows the Spearman rank between \oh\ and the other six property values in our sample. The subsequent grouping to the right (salmon) shows the rank $\mstar$ and the 5 remaining property values. We measure 21 correlation coefficients in total, 17 have high statistical significance, two are statistically significant ($\mathrm{M}_{B,g} \ \rm vs.\ log(sSFR)$, and $\mhi \ vs. \ log(sSFR)$), and two show no statistical significance ($\mhi$ vs.\ $\fg$, and log(SFR) vs.\ $\fg$; $\rm p-value > 0.05$; represented with cross-hatched bars). Horizontal dashed lines represent correlation strength thresholds (labeled along the right-side of the vertical axis).}
\label{fig:spear_rank}
\end{figure*}

\autoref{fig:spear_rank} shows the Spearman rank $\rho$ values measured between specific global properties in our sample. We compare \oh, $\mstar$, $\mathrm{M}_{B,g}$, $\mhi$, log(SFR), log(sSFR), and $\fg$ to each other, beginning with \oh\ (blue histogram blocks) on the left-hand side of \autoref{fig:spear_rank}, and ending with the correlation between log(sSFR) and $\fg$ (magenta histogram block) on the right-hand side. We classify correlation strength as, weak: $0.20 \le \rho < 0.40$, moderate: $0.40 \le \rho < 0.60$, strong: $0.60 \le \rho < 0.80$, and very strong: $\rho\ge0.80$, to correspond with classifications used in previous work \citep{moran2012,topping2021,chen2022}. We refer to Spearman rank $\rm p-values$ to weight the significance of each correlation reported in \autoref{fig:spear_rank}. We find 17 correlation coefficients exhibit a high statistical significance ($\rm p-value < 0.001$), 2 exhibit statistical significance ($\mathrm{M}_{B,g} \ \rm vs.\ log(sSFR)$, and $\mhi \ vs. \ log(sSFR)$; $\rm 0.001 <p-value < 0.05$), and 2 that exhibit no statistical significance ($\mhi$ vs.\ $\fg$, and log(SFR) vs.\ $\fg$; $\rm p-value > 0.05$).

We find a wide range of correlation strengths between properties in our sample. Most predictably we find metallicity correlates strongly with stellar mass through the MZR, and we also see metallicity correlates strongly with $\fg$. This agrees with previous work that found lower gas fractions strongly correlated with higher metallicity \citep{hughes2013}. Metallicity weakly correlates with the remaining properties in \autoref{fig:spear_rank}, including luminosity. Metallicity and luminosity correlating weakly does not support the presence of a strong LZR. Stellar mass correlates strongly with luminosity, $\mhi$, and $\fg$, but only weakly or moderately with SFR and sSFR. Thus, SFR and sSFR weakly to moderately correlate with metallicity and stellar mass, while \hi-mass and gas content strongly correlate with the properties that comprise the MZR. This is emerging evidence in support of the \hi FMR, but not the FMR.

\subsection{LZR \& MZR}
Here, we present an analysis of the LZR and MZR using our updated sample from \citet{breneman2025} described in \autoref{sec:gal_samp} which includes a total of 187 galaxies.

\begin{figure*}
\hspace{-1.0cm}
\epsscale{1.15}
\plotone{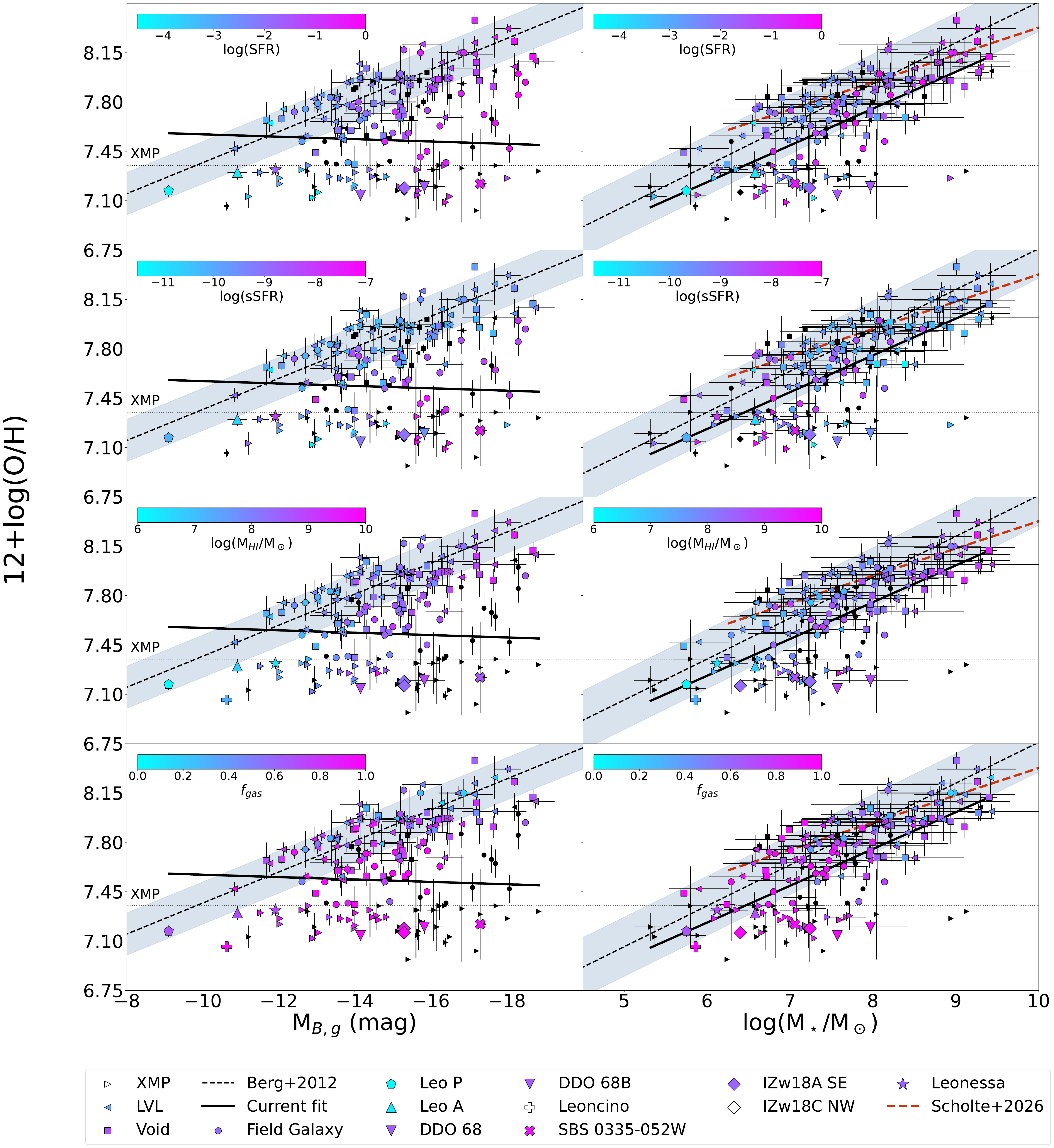}
\caption{\textit{Left column}: \oh\ vs.\ absolute $B$-band or $g$-band magnitude (luminosity: $M_B$ and $M_g$, respectively) for LVL (arrows-left), void (squares), XMP (arrows-right), and random field dIrr (circles) galaxies, including seven well-studied galaxies (DDO 68/B, IZw18A SE/C NW, Leo A, Leo P, Leoncino, Leonessa, and SBS 0335-052) with special markers defined in the legend. The dashed black line indicates the best fit line for the LZR from \citet{berg2012} (with $1\sigma$ errors shaded in blue). The solid black line represents our linear least-squares fit to the sample in \autoref{tab:dwarf_gals}. The majority of galaxies on the LZR are outliers from the \citet{berg2012} relation, causing our fit for the LZR to flatten. \textit{Right column}: \oh\ vs.\ $\mstar$ for the sample shown in the left column. The dashed black line represents the \citet{berg2012} MZR ($1\sigma$ error shaded in blue). The dashed red line represents the MZR from \citet{scholte2026}. The solid black line represents our best linear least squares fit to the sample. A majority of the systems from the sample agree with the \citet{berg2012} MZR, as does our best fit line. XMP galaxies still show a significant scatter in the parameter space, although we still measure a strong correlation between stellar mass and metallicity. \textit{Rows}: Each row in the figure shows a different property value (log(SFR), log(sSFR), $\mhi$, and $\fg$, for rows 1-4 respectively) represented on the color bar. We see that SFR and \hi-mass exhibit a positive correlation with luminosity, \hi-mass has a positive correlation with $\mstar$, and $\fg$ shows an anti-correlation with \oh, and $\mstar$. In both panels we represent the gas-phase oxygen abundance value for XMP galaxies with a horizontal dotted black line at $\rm \oh=7.35$.} 
\label{fig:lzr}
\end{figure*}

\subsubsection{LZR}
\label{sssec:lzr}
The left column of \autoref{fig:lzr} shows the LZR for our sample. Each row in \autoref{fig:lzr} is color-coded by a different variable; from top to bottom: log(SFR), log(sSFR), $\mhi$, $\fg$. Overplotted is the best fitting line for the LVL galaxies and the $1\sigma \ (0.15)$ dispersion from \citet{berg2012} ($m=-0.11 \pm 0.01, \ b=6.27 \pm 0.21$; represented with a dashed black line with uncertainties shaded in blue). We show our best fit LZR (represented by a black line) in the left column of \autoref{fig:lzr}; the slope of our LZR is approximately flat ($m=0.01$), resulting in no correlation being found between luminosity and metallicity. We also find our uncertainty is over double ($\sim 2.7 \times$) what was measured for only the LVL galaxies in \citet{berg2012}. These findings support the weak correlation coefficient ($\rho=0.32$) we find in \autoref{fig:spear_rank}. Exploring further we find a significant weakening in correlation ($\Delta\rho=-0.42$) when comparing coefficients between only the LVL systems ($\rho = 0.74$) and the complete sample ($\rho=0.32$). We determine XMP galaxies are most responsible for the decrease in correlation strength, and increase in scatter in the LZR.

While some galaxy luminosities in our sample have been updated, the overall large scatter is consistent with what was found in \citet{breneman2025}. We find that 63\% of our sample are outliers on the LZR in \autoref{fig:lzr}, with only two galaxies (Leo A and Leo P) in the XMP regime (below the dotted line) showing agreement with the LZR. The second most metal-poor system (J1234+3901; $\rm \oh = 7.03$) is the farthest outlier on the LZR at a $7.55\sigma$ offset from the trend. 

Void galaxies show a noticeable offset to lower metallicity. For comparison between separate populations, we fit the LVL and void galaxies independently. Our fit for the LVL galaxies replicates the \citet{berg2012} LZR shown in \autoref{fig:lzr}. For the void systems we find exactly the same slope as the LVL systems ($m=-0.11$), but with a $> 1\sigma$ offset to lower metallicity, consistent with previous findings \citep{pustilnik2016,pustilnik2021,pustilnik2024,pustilnik2026,kniazev2018,mcquinn2019}. 

We consider the possibility that the behavior of the LZR may not be linear at the lowest metallicities. We investigate possible quadratic trends for the LZR by expanding our fit to include higher order polynomials (2nd and 3rd degree). We find no improvement in our reduced $\chi^2$ parameter with higher order modeling, nor do we find an improvement in the root-mean-square error (RMSE). This indicates our linear and quadratic fits are capturing the same features in the data, and that the LZR can be modeled with a linear trend in the low-mass, low-metallicity regime.

It should be noted that lack of galaxies at the faint end of the LZR (magnitudes $> -12$) may be due to selection effects. Faint, quiescent metal-poor objects are more difficult to detect due in part to a Malmquist bias, and search techniques typically rely on identifying galaxies with high surface brightness features and prominent star-forming regions \citep[e.g., galaxies that have transient higher luminosities that push them away from the LZR;][]{senchyna2019,izotov2019,lin2023}. The nearly flat LZR (at $\rm \oh \sim 7.60$) in our sample could be indirect evidence of an observational boundary where current techniques for discovering faint XMP galaxies are capable of discovering brighter galaxies at subsequently lower metallicities, but incapable of probing the same population to fainter magnitudes, resulting in a surplus of the former and a dearth of the latter \citep{curti2020}.

\subsubsection{MZR}
\label{sssec:mzr}
The right column of \autoref{fig:lzr} shows the MZR for our sample. Stellar masses for 4 galaxies in the sample could not be determined and are not represented on the MZR. Overplotted is the best-fitting line from two separate studies. The first is \citet{berg2012} (dashed black line with uncertainties shaded in blue: $m=0.29 \pm 0.03, \ b=5.61 \pm 0.24, \ \sigma =0.21$) who studied a small sample of representative low-mass galaxies from the LVL catalog. The second is \citet{scholte2026} (dashed red line: $m=0.20, b=6.39$) who studied a much larger sample of systems from the DESI survey, with galaxies extending to lower masses, similar to our sample. The MZR from \citet{berg2012} and \citet{scholte2026} agree over the same range in stellar mass. We show our best fit MZR (represented with a black line) in the right column of \autoref{fig:lzr}, with $m=0.26$ and $b=5.67$, supporting the strong stellar mass-metallicity correlation coefficient we find in \autoref{fig:spear_rank}. The MZR for our sample falls within the $1 \sigma$ dispersion of the MZR reported in \citet{berg2012}. Our sample has a slightly flatter slope than the \citet{berg2012} MZR, and is offset to a lower metallicity than both \citet{berg2012} and \citet{scholte2026}.

Void galaxies show a slight offset in metallicity, and a flatter slope compared to the \citet{berg2012} MZR. Void systems exhibit a flatter trend than LVL galaxies when their MZR fits are measured independently; the slope found for void systems only is $m=0.16$. However, due to void galaxies only being slightly offset to lower metallicities than the LVL galaxies, we find the two independent trends agree over a majority of the sample's stellar mass range. In fact, only a handful of void XMP systems that are extreme outliers are responsible for differences in the trends. When these systems are removed, the fit for the non-XMP void systems almost exactly agrees with \citet{scholte2026}.

Updated stellar masses have changed the overall trend found by \citet{breneman2025} for XMP galaxies on the MZR. Many of the systems in our sample have shifted to higher masses, increasing the ratio of outliers in the XMP regime from that found in \citet{breneman2025}; approximately $69\%$ of XMP galaxies are outliers on the \citet{berg2012} MZR, compared to $40\%$ of XMP systems being outliers in \citet{breneman2025}. The majority of galaxies in the full sample ($63\%$) are still in agreement with the \citet{berg2012} MZR.

Similar to the LZR, we find XMP galaxies are the largest contributors to the intrinsic scatter on the MZR. However, unlike the LZR, a strong positive correlation between stellar mass and metallicity is present in the sample ($\rho=0.70$). The decrease in the MZR correlation coefficient found between the LVL galaxies and that of the complete sample was only $\Delta\rho=-0.07$. Approximately $2/3$ of the decrease in $\rho$ was driven by the 35 systems with the lowest metallicity. 

We also experiment with fitting a higher order polynomial to the MZR, instead of a linear relation. The reduced $\chi^2$ for our fit does not improve when we model the MZR with a 2nd- or 3rd-order polynomial. The RMSE for the linear and quadratic MZR are found to be identical, indicating that our linear fit is capturing the same features as our quadratic fit, and that the MZR follows a linear trend in the low-mass, metal-poor regime.

\subsubsection{Literature Comparison of the MZR}
\begin{figure}[h!]
\epsscale{1.2}
\plotone{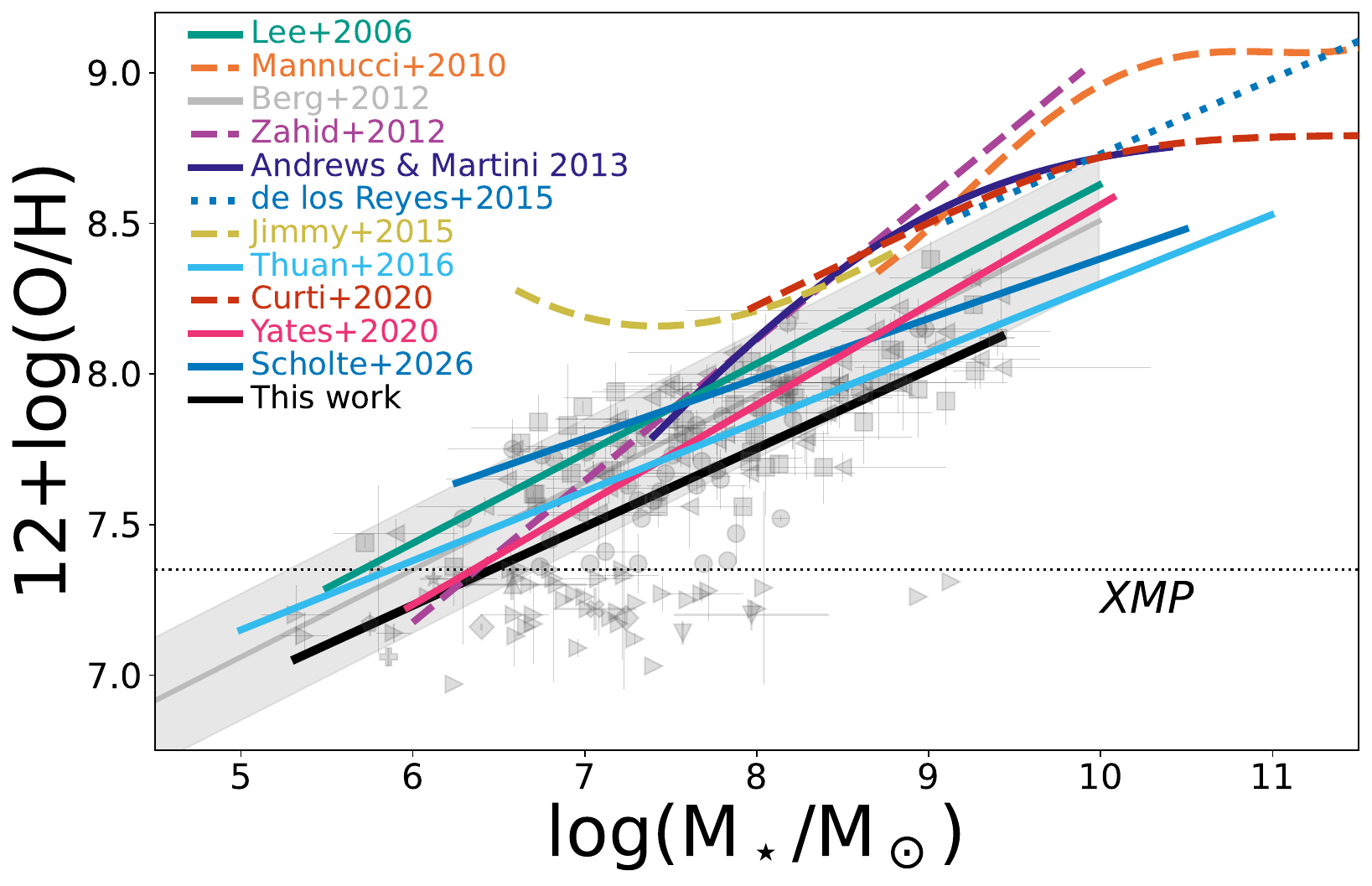}
\caption{Comparison to MZRs measured in previous studies. Our sample is shown as transparent points along our best weighted linear least squares fit represented with a solid black line. \citet{berg2012} (solid grey line) is the only MZR shown with $1\sigma$ errors shaded in grey. Solid lines indicate MZRs derived from direct method metallicities, dashed lines from strong line calibrator metallicity estimates, and dotted line from a combination of both. Direct method derived MZRs are offset to lower metallicities, and exhibit a more shallow slope than strong-line calibrator derived MZRs.}
\label{fig:mzr_lit}
\end{figure}

Here we perform a brief review of previous MZR estimates. \autoref{fig:mzr_lit} shows our sample and best fit (solid black line) over-plotted with the MZR from 11 previous studies \citep{lee2006a,mannucci2010,berg2012,zahid2012,andrews2013,delosreyes2015,jimmy2015,thuan2016,curti2020,yates2020,scholte2026} with varying mass and metallicity ranges, and using various metallicity measurement methods. Four studies used strong line calibrator methods to determine gas-phase oxygen abundances \citep[][represented with dashed lines]{mannucci2010,zahid2012,jimmy2015,curti2020}. One study used a combination of strong line and direct methods, and extended their sample out to redshift $z=0.8$ \citep[][represented with a dotted line]{delosreyes2015}. The remaining studies used direct method abundances to measure the MZR (represented with solid lines), with \citet{andrews2013} using weighted averages of stacked spectra to estimate metallicity.

Our sample represents the most metal poor regime of the MZR in \autoref{fig:mzr_lit}. We find that the best linear fit to our sample lies below all previously measured relations. Strong line calibrator method studies are all offset to higher metallicity than the direct method abundances. This offset is likely the result of strong line calibrator diagnostics derived from large star-forming samples over-estimating ISM metallicity in low-redshift galaxies \citep{yates2020}. However, there is evidence that this offset is caused by a selection effect bias where it becomes easier to detect the [\ion{O}{3}]\W4363 at lower and lower metallicity within the same mass bin \citep[e.g.,][]{curti2020}.

MZR measured using direct method abundances have a similar slope overall in \autoref{fig:mzr_lit}. They also all agree with the MZR from \citet{berg2012}, and exhibit a similar slope to the higher redshift sample from \citet{delosreyes2015}. The relations that exhibit the steepest low-mass slope are \citet{mannucci2010}, \citet{zahid2012}, and \citet{andrews2013}. While \citet{mannucci2010} and \citet{zahid2012} have metallicities measured using strong line calibrators, \citet{andrews2013} uses stacked spectra where the metallicity for each stellar mass bin is measured using the direct method; the steeper slope is possibly the result of bins being less populated at lower masses, thus biasing the metallicity lower \citep{curti2020}. We find that the \citet{curti2020} MZR nearly overlaps the \citet{andrews2013}, but then flattens out at lower mass (when extrapolated), similar to trends found from direct method studies. This is likely because \citet{curti2020} used a $T_e$-based abundance scaling when determining the metallicity for their sample.

\subsection{SFR, sSFR, \hi, $\fg$: Projections on the LZR and MZR}
\label{ssec:projects}
Here we examine SFR, sSFR, \hi-mass, and $\fg$ (represented with colorbars in the different rows in \autoref{fig:lzr}) with respect to the LZR and MZR. We begin with star forming characteristics of the sample by inspecting SFR and sSFR, and how they correlate with other properties. We then investigate the gas content in our sample by inspecting $\mhi$ and $\fg$, and the correlations they exhibit.

\subsubsection{SFR \& sSFR}
\label{sssec:sfr_ssfr}
The first row in \autoref{fig:lzr} shows SFR as a color-coded parameter (represented by the colorbar) onto the LZR and MZR. On the LZR we see a clear and well-established correlation between SFR and luminosity, where more luminous galaxies exhibit a higher SFR, supporting the very strong correlation coefficient ($\rm \rho=0.87$) we found between SFR and $\mathrm{M}_{B,g}$ in \autoref{fig:spear_rank}. This trend is not as evident on the MZR where the correlation between stellar mass and SFR was only $\rho=0.47$ (\autoref{fig:spear_rank}); the scatter in SFR increases significantly as stellar mass decreases in \autoref{fig:lzr}.

\begin{figure}[h!]
\epsscale{1.25}
\plotone{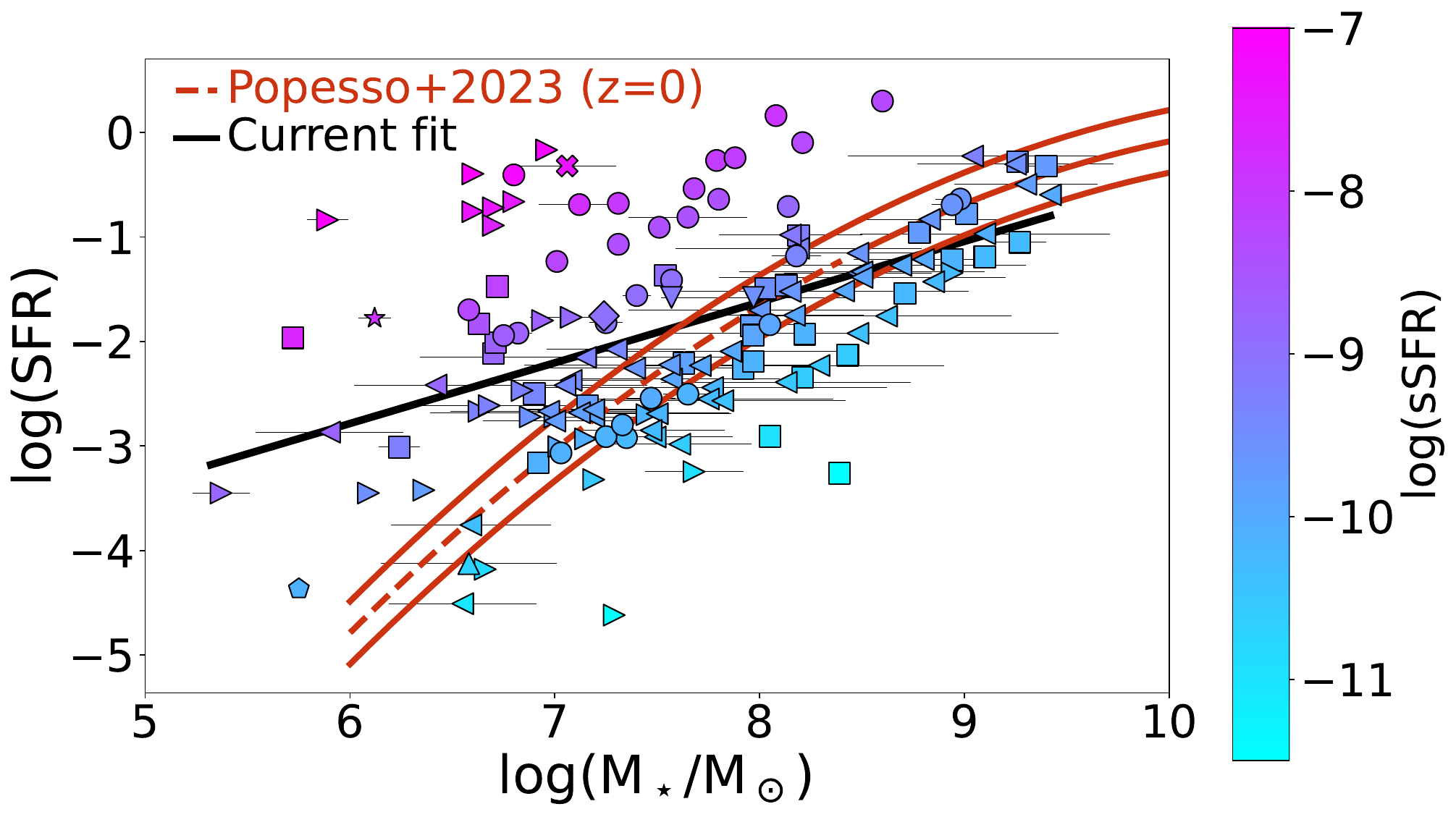}
\caption{log(SFR) vs.\ $\mstar$ for the sample. We represent log(sSFR) on the color bar. The SFMS from \citet{popesso2023} is represented with a red curve, the dashed red line represents an extrapolation of the SFMS from \citet{popesso2023}. The solid black line represents SFMS measured for the sample. There is a large scatter on the plot representative of the large span in sSFR inherent in our sample.}
\label{fig:sfms_ssfr}
\end{figure}

In \autoref{fig:sfms_ssfr}, we analyze the origin of SFR scatter in the MZR by investigating the star forming main sequence (SFMS) for our sample. The SFMS is the positive relation found between a system's stellar mass and its global SFR. Star-forming galaxies along the SFMS are indicative of systems experiencing ongoing accretion of gas fueling continuous SF. Systems above, or below, the SFMS are experiencing bursty SF, or in the process of quenching their SF, respectively. \autoref{fig:sfms_ssfr} shows log(SFR) as a function of $\mstar$, plotted against the SFMS established in \citet{popesso2023} for star-forming galaxies at low redshift. The black line in \autoref{fig:sfms_ssfr} shows the current linear fit we measure for our sample. We see that at higher masses ($\mstar \gtrsim 8.5$) our sample shows a tight grouping just under the \citet{popesso2023} trend, with few outliers above. However, the scatter above the SFMS substantially increases as we move to lower masses. This is consistent with previous studies; \citet{huang12} found an increase in sSFR dispersion for low-mass systems. We find the SFMS disappears for our sample below $\mstar \sim 7.0$, resulting in a large scatter in SFR in the metal-poor and XMP regime.

We find sSFR to substantially increase the dispersion on the SFMS from what is traditionally found. Historically, SFR exhibits a dispersion of $\sim 0.2 - 0.3$ dex along the SFMS for higher-mass ($\mstar > 9.0$) galaxies \citep{elbaz2007,noeske2007}. We find the dispersion in our sample to be $3-4$ times ($\sim 0.97$ dex) the dispersion found at higher mass. The large dispersion in our sample is mainly driven by the wide-ranging sSFR in metal-poor and XMP galaxies. Row 2 of \autoref{fig:lzr} ($\rm log(sSFR)$ is represented on the colorbar) shows that the XMP outliers on the LZR and MZR also exhibit large variations in sSFR from system to system; we do not see a strong presence of the SFMS below a metallicity of $\rm \oh \sim 7.65$. We find the SFMS for our sample moves into agreement with \citet{popesso2023}, and has an improved dispersion ($\sigma = 0.73$) when we remove systems with $\rm \oh \le 7.65$. This also results in moderate and strong correlations emerging between SFR and metallicity ($\rho=0.51$), and SFR and stellar mass ($\rho=0.67$). 

Adding a SFR contribution to the MZR likely \textit{increases} the scatter when including lower-mass and more metal poor galaxies. When considering the large dispersion in \autoref{fig:sfms_ssfr}, absence of a SFMS for $\mstar < 7.0$, combined with the volatile SFR and sSFR found in metal-poor and XMP galaxies, and weak correlations between SFR/sSFR and metallicity, we do not find any evidence that metallicity exhibits a secondary dependence on SFR. Indeed, sSFR showing a weaker correlation with metallicity than SFR in \autoref{fig:spear_rank} implies that SFR may be incapable of regulating the scatter in the MZR for our sample.

\subsection{\hi\ \& $\fg$}
The third row in \autoref{fig:lzr} shows the atomic \hi-mass ($\mhi$; represented with a colorbar) on the LZR and MZR. We find a strong correlation between $\mhi$ and luminosity ($\rho=0.80$), which, given the strong correlation between SFR and luminosity, is an expected consequence of the Kennicutt-Schmidt relation \citep{schmidt1959,kennicutt1998,roychowdhury2014}. For the MZR, we find that \hi-mass shows a weak and approximately identical correlation with metallicity as SFR does ($\rho=0.32$). However, unlike SFR, we find that $\rm \mhi$ correlates strongly with $\mstar$ ($\rho=0.63$), an indication that \hi-mass may play an important role in governing systems along the MZR. 

\begin{figure}[h!]
\epsscale{1.25}
\plotone{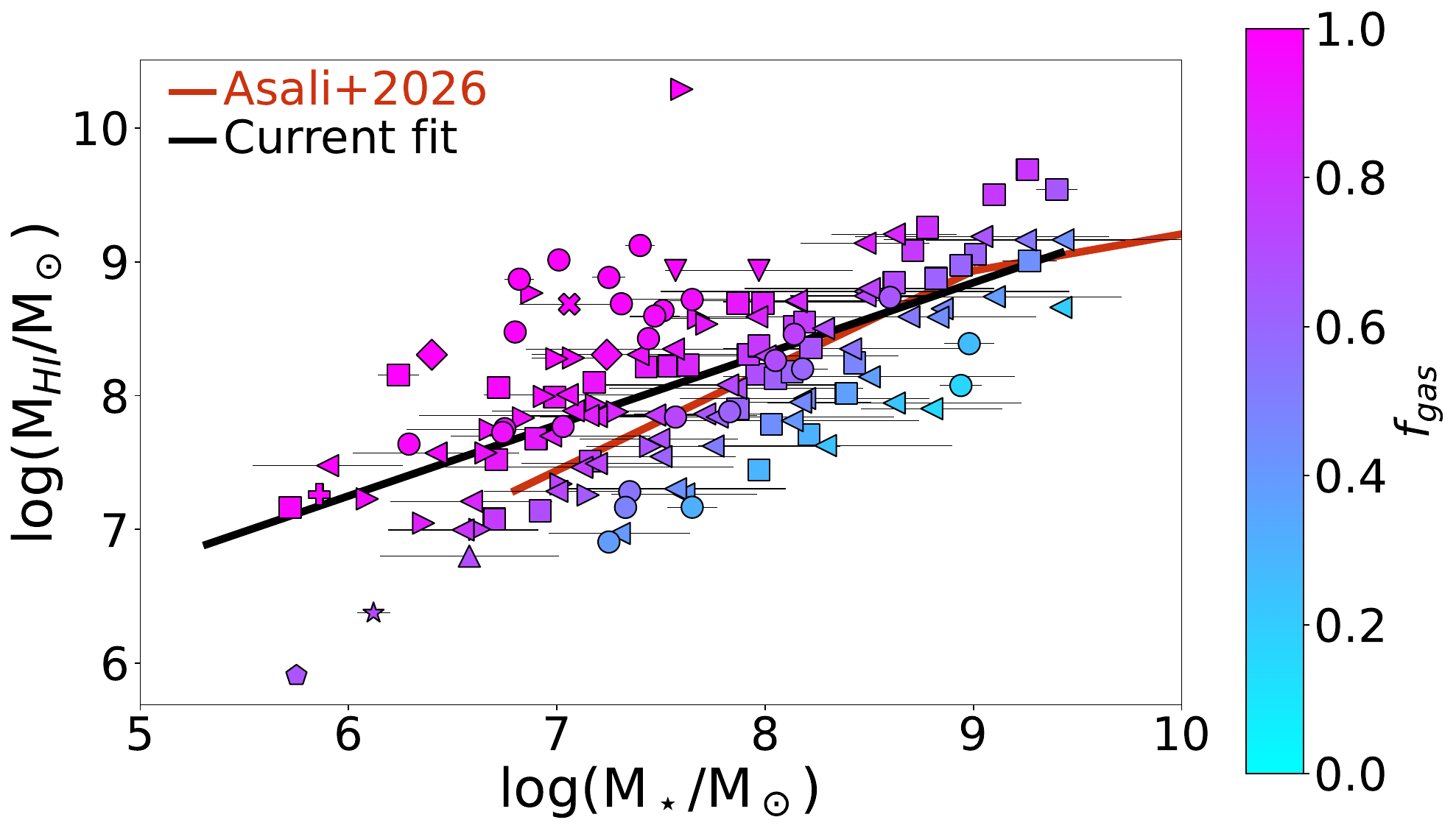}
\caption{$\mhi$ vs.\ $\mstar$ for the sample. The \hi-stellar mass broken power-law relation from Asali et al. 2026 is represented as a solid red line. We show $\fg$ represented on the color bar. The solid black line represents the best fit \hi-stellar mass relation for our sample. Aside from a few outliers, a very tight relation is observed across the entire mass range. The sample agrees with the Asali et al. 2026 relation at higher mass, but then deviates at lower masses due to the extremely gas-rich characteristics of the lowest mass galaxies in our sample.}
\label{fig:mhi_mstr}
\end{figure}

We can explore the origin of \hi-mass scatter on the MZR through the \hi-to-stellar mass relation. \autoref{fig:mhi_mstr} shows $\mhi$ as a function of $\mstar$ for our sample plotted against the broken power-law \hi-to-stellar mass relation (represented by a red line) found by Asali et al. 2026 (submitted) for systems in the \textit{Satellites Around Galactic Analogs} (SAGA) catalog. We also overplot our best-fitting line for the sample, represented by the black line. We find our sample agrees with Asali et al. 2026 at higher masses, but diverges at lower masses. This is due to the increased gas-richness of our sample relative to the SAGA systems. This difference in overall gas content relative to stars is expected given the environmental differences between the samples. The dispersion ($\sim 0.54$ dex) in our \hi-stellar mass relation in \autoref{fig:mhi_mstr} is approximately half of that found on the SFMS in \autoref{fig:sfms_ssfr}. We also find that, unlike log(SFR) in \autoref{fig:sfms_ssfr}, the scatter for $\mhi$ values in \autoref{fig:mhi_mstr} does not increase as we move to lower masses.

In the fourth row of \autoref{fig:lzr} ($\fg$ represented by a colorbar) we see a clear and strong anti-correlation between $\fg$ and metallicity, where XMP galaxies are also extremely gas rich. A number of metal-poor and XMP galaxies `saturate' with $\fg \sim 1.0$, increasing the average gas-mass fraction for our sample to $\left\langle \fg \right\rangle = 0.73$, which is $22\%$ higher than the average for low-mass star-forming galaxies \citep[$\left\langle \fg \right\rangle_{\rm dIrr} \sim 0.6$;][]{geha2006}. The majority of systems in our sample become saturated at $\rm \oh \sim 7.65$, corresponding to a gas-phase oxygen abundance that is approximately twice the XMP threshold. We note that this is the same oxygen abundance value below which the SFMS is no longer apparent, i.e., where galaxies begin exhibiting substantial scatter in SFR and sSFR values in \autoref{fig:sfms_ssfr}. However, unlike SFR on the SFMS, we find only a minor ($<15\%$) improvement of the dispersion in the \hi-stellar mass relation, and no increase in correlation strength between \hi-mass and metallicity when removing systems with $\rm \oh \le 7.65$ from our analysis. 
 
We also note that \textit{only} XMP saturated galaxies are outliers on the MZR, indicating that deviations away from the MZR are driven by a galaxy being both XMP, and extremely gas-rich. And, while these saturated XMP galaxies are largely responsible for outliers on the LZR and MZR in \autoref{fig:lzr}, they do not subsequently appear as significant outliers on the \hi-stellar mass relation in \autoref{fig:mhi_mstr}. This implies that adding an \hi-mass contribution to the MZR likely \textit{decreases} the scatter. Indeed, we find evidence that metallicity exhibits a secondary dependence on \hi-mass, when we consider the tight correlation found between systems on the \hi-stellar mass relation, and that XMP galaxies contributing to scatter on the MZR do not exhibit large deviations from the trend in \autoref{fig:mhi_mstr}. This secondary dependence is also evident in the dichotomy between \hi-mass correlating weakly with metallicity, and $\fg$ correlating strongly with metallicity in \autoref{fig:spear_rank}, which is preliminary evidence that \hi-mass contributes to regulating scatter in the MZR.

\subsubsection{Atomic Gas Sequence}
The chemical evolution regulating properties of gas content can be examined through the atomic gas sequence ($\rm \mhistar \ vs. \ \mstar$). The efficiency and timescales that galaxies process their available gas depends on multiple factors, such as mass, rotational velocity, and morphology, to name a few. Historically, shallow potential wells correlate with efficient outflows, low rotational velocities correlate with efficient inflows, and less-dense morphologically-irregular ISM conditions correlate with inefficient SF \citep{bradford2015,maddox2015,scholte2024}. These qualities are in contrast to what is observed for higher-mass ($\mstar \gtrsim 9$) systems \citep{catinella2018}. A transitional mass where inflow, outflow, and SF efficiencies flip has been identified in multiple studies as a change in slope of the atomic gas sequence at $\mstar \sim 9.0$ \citep{bradford2015,maddox2015,scholte2024}. This contrast in efficiencies between high- and low-mass galaxies may also be indicative of a transition between high-mass systems being dominated by SF (i.e., the FMR), and low-mass systems being dominated by gas content (i.e., the \hi FMR).
\begin{figure}[h!]
\epsscale{1.25}
\plotone{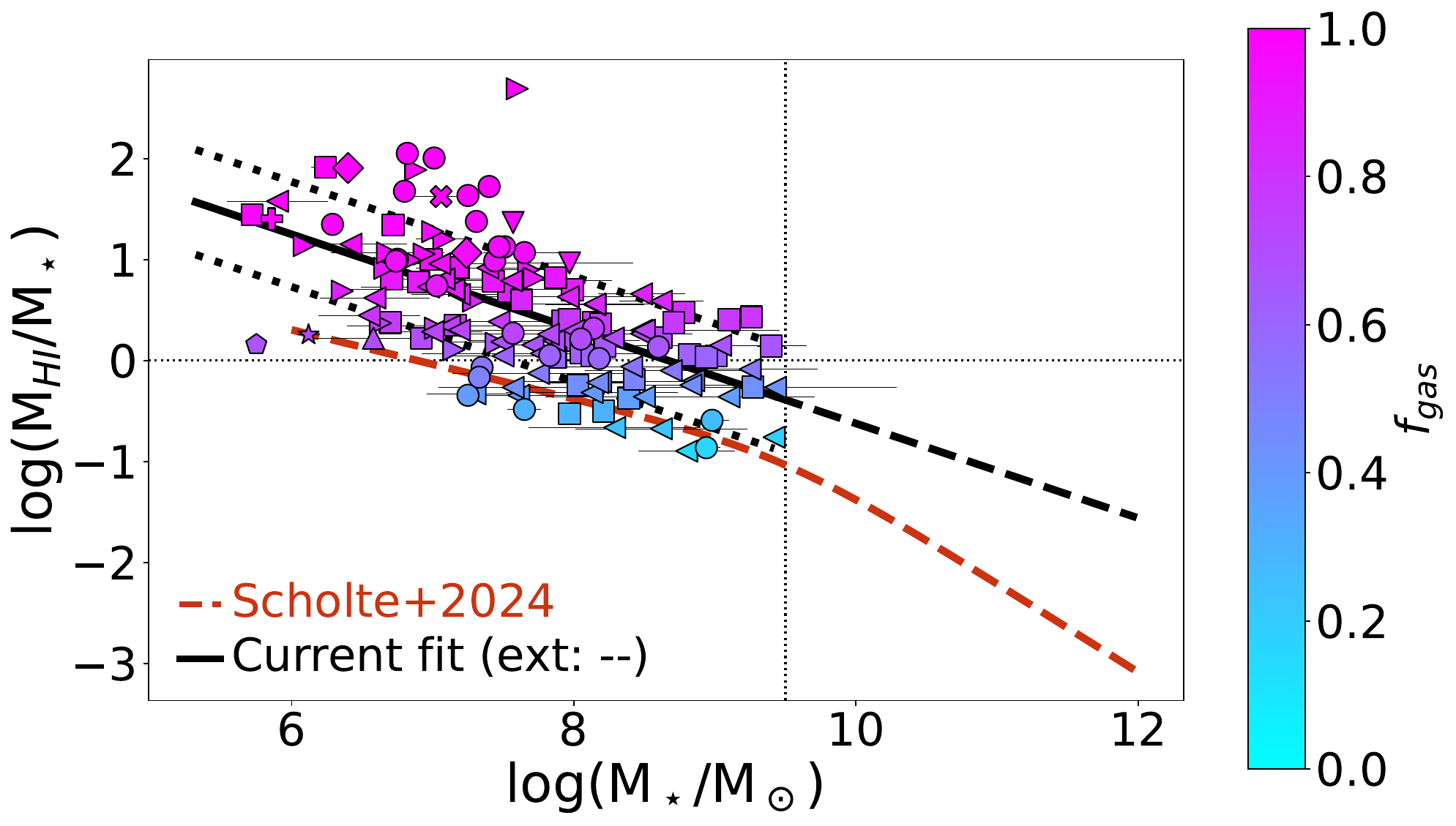}
\caption{The atomic gas sequence ($\mhistar$ vs.\ $\mstar$) for the sample, with $\fg$ represented on the colorbar. We show the broken power-law fit from \citet{scholte2024} as a dashed red line, with the transitional stellar mass ($\mstar = 9.5$) as a dotted vertical black line. The best linear least squares fit to our sample is shown as a solid black line (with dotted black lines at $1\sigma$ errors), and extrapolated to higher masses as a dashed black line. Our sample is in agreement with \citet{scholte2024} in the low-mass regime, where galaxies along the atomic gas sequence are thought to be efficient at accreting and expelling gas, but inefficient at SF.}
\label{fig:atom_gas}
\end{figure}

\autoref{fig:atom_gas} shows our sample on the atomic gas sequence, with $\fg$ represented on the colorbar, and our best fit as a black line (extrapolated to higher $\mstar$ with a dashed black line), and $1 \sigma$ errors as dotted lines. We also show the atomic gas sequence fit from \citet{scholte2024} as a dashed red line. \citet{scholte2024} investigated the atomic gas sequence over a wide range of stellar and \hi\ masses using stacked spectra from the DESI and ALFALFA surveys. They concluded that the break in the atomic gas sequence occurred at $\mstar = 9.50$ for their line flux limited sample (representative of galaxies in their sample where \oh\ could be determined). They identified that this turnover in the trend coincided with physical transitions in the average morphological features, densities, and velocity attributes of galaxies in their sample. In \autoref{fig:atom_gas} we find the trend in our sample agrees with the low-mass end of the broken atomic gas sequence found in \citet{scholte2024}. Although our galaxies are offset above the trend in \citet{scholte2024}, this stems from our sample including ALFALFA \hi-detections, and similarly, systems that have individual 21cm emission line detections and measurements.\footnote{\citet{scholte2024} noted that the offset of their trends below the \citet{maddox2015} sample was the result of the latter using only \hi-detected ALFALFA systems, which enhanced their gas-mass fractions considerably.}

\subsection{MZR Secondary Dependence}
\label{ssec:mzr_sec_dep}
In the previous sections we found preliminary evidence for a secondary dependence of metallicity on \hi-mass, but not on SFR. Secondary dependencies of the MZR on SFR and \hi\ content have been explored by previous studies with no consensus on what physical drivers are contributing more fundamentally to the scatter on the MZR \citep{delosreyes2015,brown2018}. Here we investigate both variables as potential secondary dependencies, first through SFR with the FMR \citep[e.g.,][]{mannucci2010}, then through \hi\ content with the \hi FMR \citep[e.g.,][]{bothwell2013}.

\subsubsection{FMR}
\label{sssec:fmr}
We begin by investigating the FMR using the projection of minimum scatter method used by \citet{mannucci2010,yates2012,curti2020,li2023} (among others). This method collapses the 3D parameter space of the FMR into a 2D plane that linearly combines $\mstar$ and log(SFR) on the same axis. The projection of minimum scatter method assumes the following the logic: If metallicity has a secondary dependence on SFR, adding/subtracting log(SFR) to the $\mstar$ axis of the MZR will reduce the scatter. We define this 2D plane as $\rm Z_{gas}-\mu_\alpha$, where $\rm Z_{gas}=\oh$, and $\rm \mu_\alpha = log(M_\star)-\alpha log(SFR)$, \citep{mannucci2010}. The free parameter ($\alpha$) is used to determine the dependency of \oh\ on SFR with $\alpha = 0$ indicating no dependence, and $\alpha = 1$ indicating a dependence of $\rm (sSFR)^{-1}$. \citet{mannucci2011} found $\alpha=0.32$ minimized the dispersion in the $\rm Z_{gas}-\mu_\alpha$ plane for galaxies at $z \le 2.5$. More recently, \citet{curti2020} found a stronger dependence on SFR of $\alpha= 0.65$ when they investigated the FMR using galaxies that had a metallicity measured with a $T_e$-based calibrator.

We perform our own minimization using the $\mu_\alpha$ metric. To begin, we measure a second-order weighted least squares fit of the sample in the $\rm Z_{gas}-\mu_{0.0}$ plane (i.e., at $\alpha=0.0$; the MZR). We then iterate through $\alpha$ values ranging from $-1.0$ to $1.0$ ($\rm step \ size = 0.01$), modeling the data at each $\alpha$ value using a second degree polynomial. After measuring the dispersion we calculated the RMSE for both the initial weighted least squares fit, and polynomial fit of the current $\alpha$ value. We then determined the $\alpha$ value that correlated with the minimum calculated RMSE. We found that $\alpha_{\rm min}=0.04$ correlates with the minimum amount of scatter on the FMR. This indicates that there is no secondary dependence of metallicity on SFR for our sample. This corroborates our findings from \autoref{fig:spear_rank} and \autoref{ssec:projects}, where we found that combining $\mstar$ with log(SFR) (in the form of log(sSFR)) showed a weaker correlation than between only SFR and metallicity. 
\begin{figure}[h!]
\epsscale{1.2}
\plotone{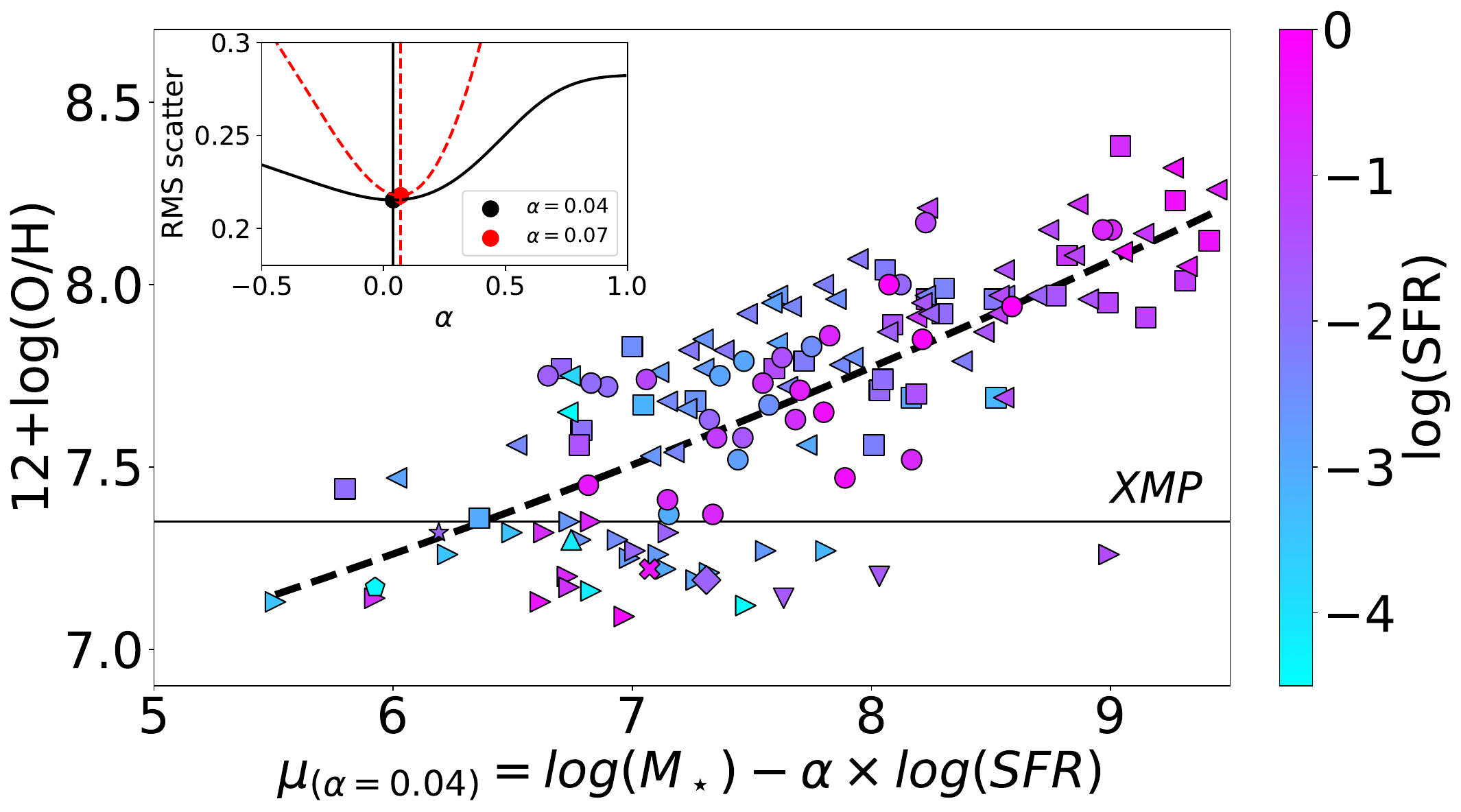}
\caption{The projection of minimum scatter for the FMR ($\rm Z_{gas}-\mu_\alpha$). We show log(SFR) on the color bar. The inset figure shows the RMSE vs.\ $\alpha$, with the lowest MZR ($\alpha=0.0$) and iterated FMR ($\alpha=n$) RMS minimization value indicated with a red ($\alpha_{min} =0.07$) and black ($\alpha_{min} =0.04$) circles, respectively. We represent the best 2nd degree polynomial fit of the minimized FMR sample with a dashed black line. XMP galaxies span a large range in SFR, making the $\mu_\alpha$ metric incapable of minimizing the scatter on the MZR.}
\label{fig:pro_min_scat_fmr}
\end{figure}

\autoref{fig:pro_min_scat_fmr} shows the projection of minimum scatter on the FMR for our sample. We show the RMSE vs.\ $\alpha$ values on the inset figure where the red line indicates the RMSE from the initial weighted least squares fit ($\mu_{0.0}$), and the black line indicates the second order polynomial RMSE for the current $\mu_\alpha$. The dispersion for $\mu_{0.0}$ and $\mu_\alpha$ minimize at approximately the same value ($\alpha_{\rm min} \sim 0.0$). The RMS minimization curve is moderately steep surrounding the minimum, indicating a small confidence interval for $\alpha_{\rm min}$. We find that our $\alpha_{\rm min}$ disagrees with the majority of previous studies, but agrees with findings from \citet{delosreyes2015}, who found a minimum $\alpha$ value of $0.05$, albeit with a larger confidence interval. We represent SFR on the colorbar to help visualize which systems are affected the most by changing $\alpha$ values. XMP galaxies are the farthest outliers on $\rm Z_{gas}-\mu_\alpha$, but also represent the population of galaxies that are the least responsive to changing $\alpha$ values. Our best fit polynomial is indicated with a black dashed line.

\subsubsection{\hi FMR}
\label{sssec:hifmr}
Now, we investigate the \hi FMR using the projection of minimum scatter method. We utilize the parameter space $\rm Z_{gas}-\eta_\beta$, where $\rm \eta_\beta = log(M_\star)-\beta [log(M_{HI}) - 7.86]$ \citep{bothwell2013,jimmy2015}.\footnote{This is a slight variation on the $\eta_\beta$ used in previous studies. \citet{bothwell2013,jimmy2015} subtracted a factor of 9.80 (the median value for \hi-mass in their samples) from their $\rm log(M_{HI})$ term. We correct this value to reflect the median \hi-mass value for our sample. This scaling factor is used for increasing comparability between $\eta_\beta$ and $\mu_\alpha$ by centering their ranges on the x-axis, but it does not affect the results of the analysis.} Here, the free parameter ($\beta$) represents dependence on \hi-mass to minimize the scatter on the MZR, with $\beta=0$ indicating no dependence, and $\beta=1$ indicating a dependence of $\rm (M_{HI}/M_\star)^{-1}$. \citet{bothwell2013} found a minimization factor of $\beta=0.35$ in their study looking at $\sim 4500$ galaxies from the ALFALFA survey. \citet{jimmy2015} found a slightly lower $\beta = 0.32$ minimized the scatter for the $\sim 5400$ ALFALFA/SDSS galaxies in their study.

As we did with the FMR, we also perform a minimization using \hi-mass and the $\eta_\beta$ metric. We use the same techniques: iterating through $\beta$ values ranging from $\rm -1.0 \ to \ 1.0$; applying a second-order polynomial fit to the data; measuring the RMSE; deriving the $\beta$ value corresponding to the minimum RMSE. We determined that $\beta_{\rm min} = 0.36$ returns the lowest dispersion for our sample. This agrees with our findings in \autoref{ssec:projects} where we found that combining $\mstar$ with $\rm \mhi$ in the form of $\mhistar$ exhibited a stronger correlation with metallicity than \hi-mass alone. We also note that the Spearman rank between $\rm \oh \ vs.\ \mhistar$ ($\rho=0.63$) is the same as $\fg$, and stronger than the correlation between $\rm \oh \ vs.\ \mhi$ ($\rho=0.32$) in \autoref{fig:spear_rank}.
\begin{figure}[h!]
\epsscale{1.2}
\plotone{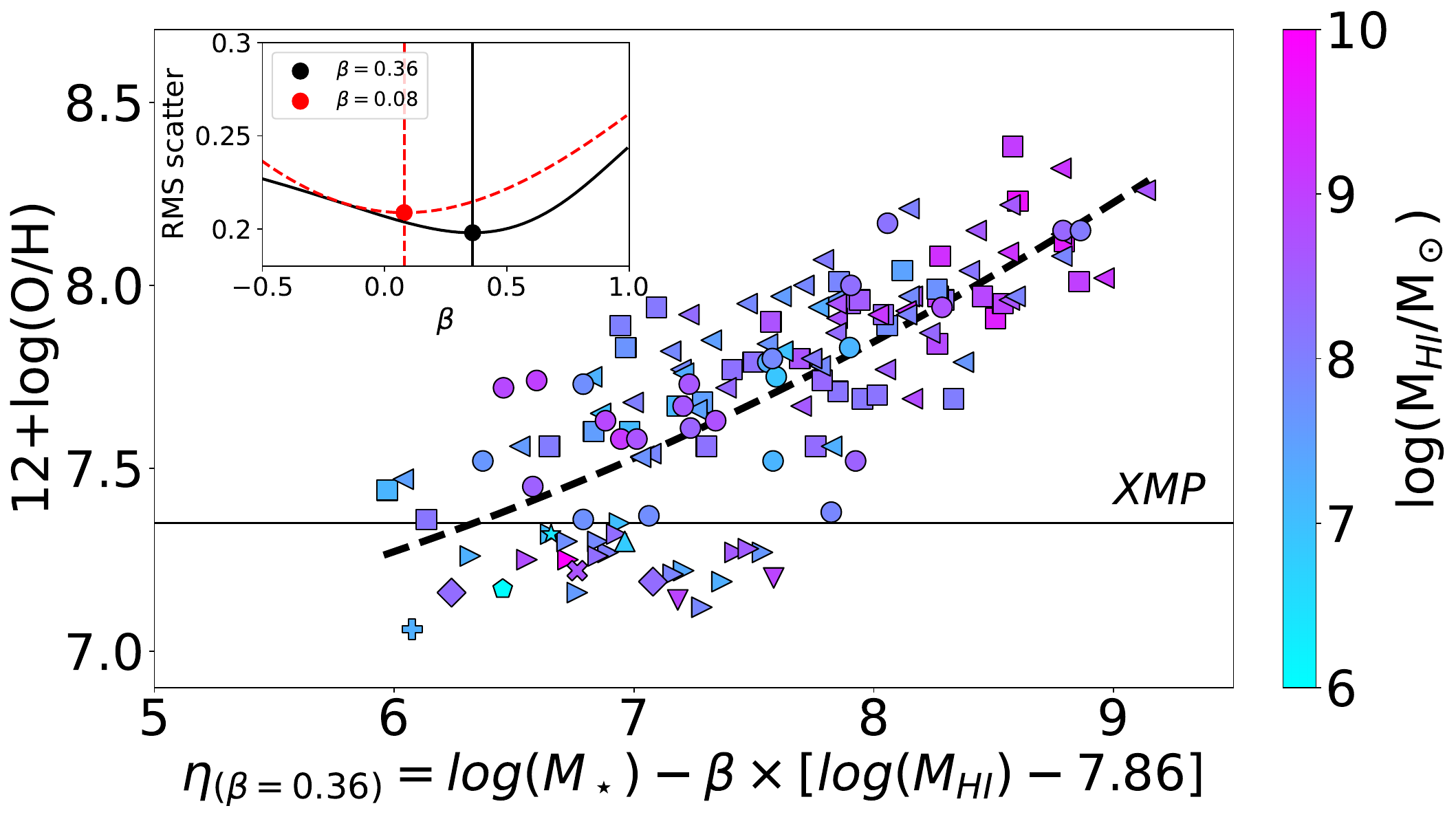}
\caption{The projection of minimum scatter for the \hi FMR ($\rm Z_{gas}-\eta_\beta$). We show $\mhistar$ on the color bar. The inset figure shows the RMSE vs.\ $\beta$, with the lowest MZR ($\beta=0.0$) and iterated \hi FMR ($\beta=n$) RMS minimization value indicated with a red ($\beta_{min} =0.08$) and black ($\beta_{min} =0.36$) circles, respectively. We represent the best 2nd-degree polynomial fit of the minimized \hi FMR sample with a dashed black line. XMP galaxies show much less variance in $\mhi$ than they did in SFR in \autoref{fig:pro_min_scat_fmr}, making the $\eta_\beta$ metric capable of minimizing the scatter on the MZR to a greater degree than SFR with the $\mu_\alpha$ metric.}
\label{fig:pro_min_scat_hifmr}
\end{figure}

\autoref{fig:pro_min_scat_hifmr} shows the projection of minimum scatter on the \hi FMR for our sample. The inset figure shows RMSE vs.\ $\beta$ with the red line indicating the RMSE from the initial weighted least squares fit ($\eta_{0.0}$), and the black line indicating the RMSE on the second order polynomial fit to the current $\eta_\beta$. Unlike our $\alpha_{\rm min}$ value for the FMR, our measured $\beta_{\rm min}=0.36$ is in excellent agreement with previous findings \citep[$0.35, 0.32$;][respectively]{bothwell2013,jimmy2015}. $\mhi$ is represented on the colorbar, we notice significantly less variation in \hi-mass between higher and lower metallicities than we saw for log(SFR) values in \autoref{fig:pro_min_scat_fmr}. Our best fit polynomial is indicated with a black dashed line. We note that the curve surrounding the minimum for $\beta$ is not steep, and the RMSE difference between $\eta_{0.08}$ and $\eta_{0.36}$, is $-0.007$, indicating a larger confidence interval for $\beta_{\rm min}$ than we found for $\rm \alpha_{min}$. We also draw attention to the slightly lower minimum RMSE value displayed in \autoref{fig:pro_min_scat_hifmr} ($\mathrm{RMSE}_{min} = 0.20$) compared to \autoref{fig:pro_min_scat_fmr} ($\mathrm{RMSE}_{min} = 0.22$), supporting evidence that \hi-mass performs better than SFR does at regulating the scatter on the MZR.

\subsubsection{Principal Component Analysis}
Here, we use PCA to quantify and compare the presence of the FMR and \hi FMR in the low-mass, low-metallicity regime. We follow methods presented in previous studies, where PCA was used to investigate the presence of the FMR by examining if the 3D space represented by stellar mass, SFR, and metallicity could be explained using a 2D plane \citep{hunt2012,hunt2016,laralopez2013,delosreyes2015}. Our approach utilizes PCA to determine which parameter, SFR or \hi-mass, is better at reducing the scatter on the MZR by comparing the explained variance of the FMR to the \hi FMR. PCA linearly transforms data to an orthonormal basis by diagonalizing the covariance matrix to determine principal components (PCs; eigenvectors) that account for all of the variance in the data. This translates to defining the FMR and \hi FMR planes using 3 PCs, where the first two components (PC1 and PC2) are orthogonal eigenvectors defining the length and width of the plane, and the third eigenvector (PC3) defines the thickness of the plane; a thinner plane correlates to a more well-defined and stronger relation. 

Our sample displayed characteristics that are favorable for PCA. First, PCA works well for data that follows a linear trend; we found linear relations between all the relevant properties used to investigate the FMR and \hi FMR (MZR (\autoref{fig:lzr}; left column); SFMS (\autoref{fig:sfms_ssfr}); \hi-stellar mass relation (\autoref{fig:mhi_mstr})). Second, our sample covers a large range in metallicity ($1.41$ dex), stellar mass ($\sim 4.3$ dex), SFR ($\sim 5$ dex), and \hi-mass ($\sim 4.2$ dex), offering a large parameter space over which to apply PCA. We use the PCA class in the {\tt Scikit-learn} python package to perform this analysis \citep{pedregosa2011}.
\begin{figure*}
\epsscale{1.1}
\plotone{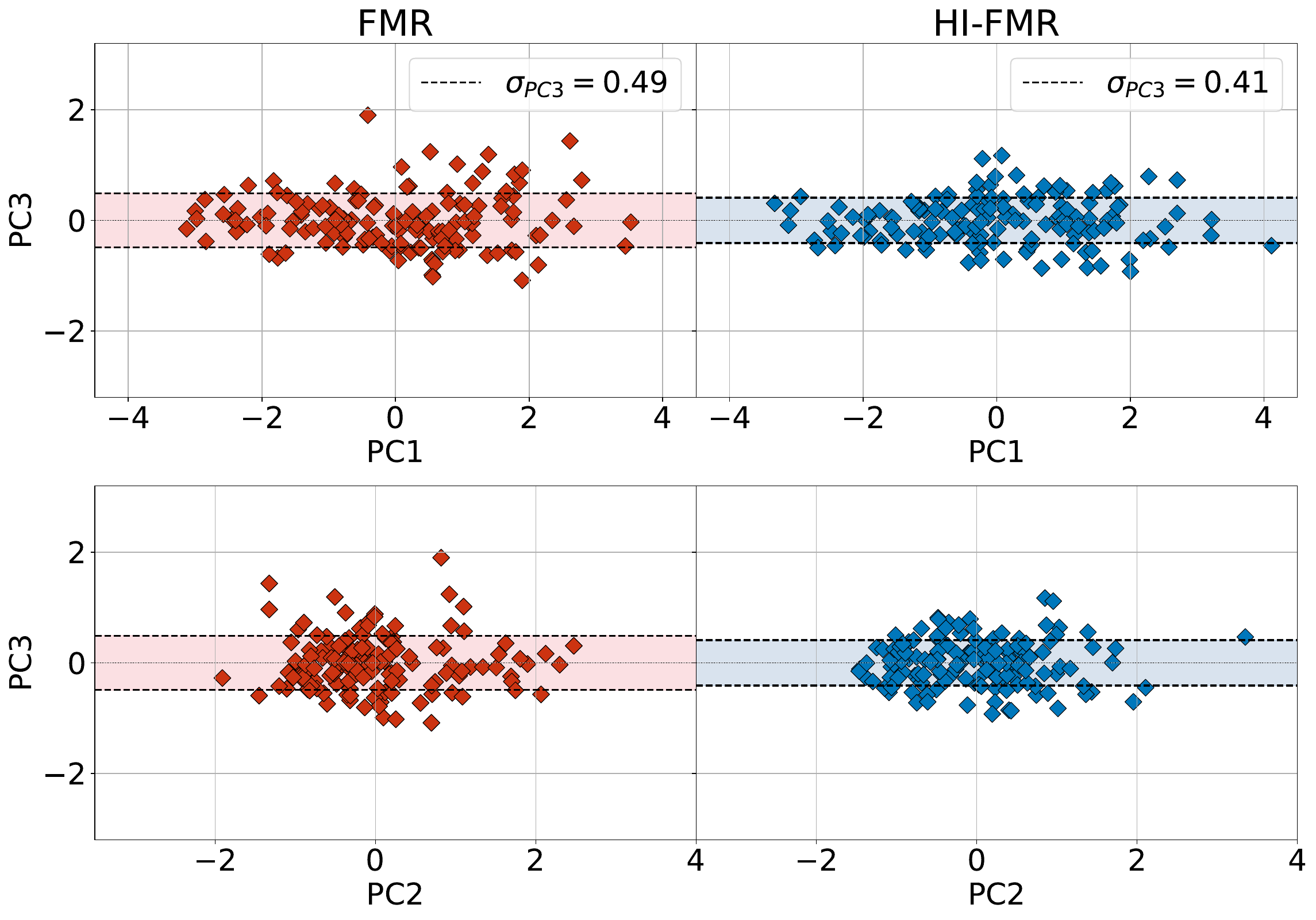}
\caption{The plane formed from the PCA of the FMR (\textit{left column}) and \hi FMR (\textit{right column}) from an edge-on perspective, and centered on the origin to improve comparability. In the first row we see PC3 as a function of PC1, where PC1 shows a large dispersion while PC3 shows the least dispersion. The ``thickness'' of the plane is represented by the $1\sigma$ uncertainties in PC3 about the origin for the FMR (shaded in red), and the \hi FMR (shaded in blue). The second row shows a similar representation, but with PC2 on the x-axis. The FMR shows a larger dispersion in PC3 values ($\sigma_{PC3}$;shaded region) than the \hi FMR. The red and blue shaded regions in the plots can be thought of as the thickness of the respective FMR and \hi FMR planes, where the FMR plane is $\sim 0.16$ thicker than the \hi FMR plane.}
\label{fig:pca}
\end{figure*}

We begin by using PCA to confirm that the FMR and \hi FMR are well defined by a plane in their respective parameter space. For the FMR, we find $91\%$ of the variance was contained within PC1 and PC2. The explained variance increased slightly to $94\%$ for PC1 and PC2 on the \hi FMR, indicating the \hi FMR plane is capable of explaining more variance in the MZR than the FMR plane is. We find that our \hi FMR PCA more closely matches results from previous studies applying PCA to the FMR \cite[PC1 and PC2 explained $\sim 97-98\%$ of variance in the FMR in][]{hunt2012}. Our results confirm previous studies that also found a 2D plane was capable of describing the $\rm \mstar$-$\rm log(SFR)$-$\rm \oh$ 3D space \citep{hunt2012,hunt2016}.

\autoref{fig:pca} shows the PCs for our sample, with the results from the FMR in the left column (red diamonds), and results from the \hi FMR in the right column (blue diamonds). The first row plots PC3 vs.\ PC1, and the second row PC3 vs.\ PC2. PC1, PC2, and PC3 are eigenvectors constructed of linear combinations of our property values:
\begin{align} 
\label{eq:princ_comp}
    &\rm PC = \alpha x + \beta y + \gamma z \notag \\
    \notag \\
    &\rm x \equiv \mstar \notag \\
    &\rm y \equiv \log(\mathrm{SFR}) \ \text{or} \ \mhi \notag \\
    &\rm z \equiv \oh \notag \\ \notag
\end{align}
with $\left\langle \alpha,\beta,\gamma \right\rangle$ representing the respective eigenvector. It should be noted that to improve comparability between the FMR and \hi FMR we center the components before performing the analysis (equivalent to subtracting the mean from each of the x, y, and z variables), hence the axes in \autoref{fig:pca} being centered on the origin. For our sample we found the following PCs\footnote{Here we consider the magnitude of the PC only. Positive or negative values in front of PCs have no effect on a parameter's influence.}:
\begin{align} 
    &\rm FMR: \notag\\
    &\rm PC1 =  \left\langle -0.64x,-0.49y,-0.60z \right\rangle \notag \\
    &\rm PC2 =  \left\langle -0.19x,0.85y,-0.49z \right\rangle \notag \\
    &\rm PC3 =  \left\langle 0.75x,-0.20y,-0.63z \right\rangle \notag \\
    \notag \\
    &\rm HIFMR: \notag \\
    &\rm PC1 =  \left\langle -0.64x,-0.52y,-0.56z \right\rangle \notag \\
    &\rm PC2 =  \left\langle -0.05x,0.76y,-0.65z \right\rangle \notag \\
    &\rm PC3 =  \left\langle 0.76x,-0.39y,-0.52z \right\rangle \notag \\ \notag
\end{align}
The influence on variance from stellar mass, SFR/\hi-mass, and metallicity varies significantly between relations, and their components. PC1 shows an almost equal influence from all three parameters (stellar mass, SFR/\hi-mass, and metallicity). The parameters influencing PC2 show a much larger contrast between the FMR and the \hi FMR than PC1. On the FMR, SFR dominates the influence in PC2, with metallicity and stellar mass showing a moderate, and low influence, respectively. However, on the \hi FMR we see that stellar mass had almost no influence on PC2, and \hi-mass and metallicity show an almost equal influence, similar to PC1. For PC3, stellar mass (equally) dominates on both the FMR and the \hi FMR, although \hi-mass shows a stronger influence on the \hi FMR ($\beta=0.39$) than SFR ($\beta=0.20$) does on the FMR. We find that the FMR and \hi FMR show an almost equal dependence on stellar mass, SFR/\hi-mass, and metallicity to account for their largest variance (PC1). 

The PCs shown in \autoref{fig:pca} define the FMR and \hi FMR planes. PC1 (x-axis in the top row of \autoref{fig:pca}) clearly exhibits the largest spread over the parameter space and accounts for 68\% and 72\% of the variance on the FMR and \hi FMR, respectively. PC2 (x-axis in the bottom row of \autoref{fig:pca}) shows the second largest spread and accounts for 23\% and 22\% of the variance on the FMR and \hi FMR, respectively. PC3 (y-axis in both rows) shows the smallest spread, only accounting for 9\% and 6\% of the variance on the FMR and \hi FMR, respectively. Unlike PC1 and PC2, accounting for a larger variance in PC3 results in a ``thicker plane" (i.e., a weaker relation with larger uncertainty). 

The \textit{thickness} of the PCA plane is defined by the square root of the variance ($\sigma$) for PC3. The standard deviation for PC3 is represented by the shaded regions in \autoref{fig:pca}, with the value for a relation's respective $\rm \sigma_{PC3}$ given in the legend (FMR: $\sigma = 0.49$; \hi FMR: $\sigma = 0.41$). The perspective of \autoref{fig:pca} is edge-on to the plane determined by our PCA. We see that the PCA planes for the FMR and \hi FMR have a similar thickness (uncertainty), although the \hi FMR plane is slightly thinner, and therefore exhibits a tighter relation than the FMR.

\section{Discussion}
\label{sec:dis}
In \autoref{sec:analy} we saw that the diverse nature of galaxies in our sample have added significant scatter to the LZR and MZR measured in previous studies (\autoref{fig:lzr}). We also found that galaxies in the XMP regime are found to be extreme outliers on both relations; outliers on the MZR uniquely diverge to lower metallicities (see \autoref{fig:mzr_lit}). We find a moderate secondary dependence for metallicity on \hi-mass in the form of the \hi FMR, but little or no significant secondary dependence on SFR through the FMR. In a physical sense, galaxies that lie along the MZR display characteristics that suggest their chemical evolution is governed by self-regulating processes: inflows of pristine gas fuel SF that in turn drives galactic winds that expel enriched ISM through outflows. In high-mass galaxies these processes exhibit a strong, positive correlation with each other. However, in the low-mass metal-poor regime of our sample, we see evidence that these self-regulating processes begin to break down. The variance on the MZR has increased for our sample, from $\sigma=0.21$ \citep{berg2012} to our measured $\sigma=0.24$, which is likely driven by the significant amount of scatter found at low-metallicity. Here we discuss what these results imply for chemical evolution pathways in nearby, low-mass galaxies.

\subsection{LZR and MZR}
\label{ssec:dis_lzr_mzr}
As stated in the introduction, the properties of galaxies that agree with the LZR and MZR are thought to be driven primarily by secular chemical evolution processes. The metallicity of low-mass galaxies along the MZR is suspected of being dominated by inefficient star formation and the loss of metals via stellar feedback-driven outflows. Many studies have found outflows to be extremely efficient at expelling metals from low-mass systems \citep{garnett2002,dalcanton2007,peeples2009,chisholm2018,collins2022,mcquinn2026,mcquinn2026b}. Indeed, \citet{hamelbravo2024} found mass-loaded outflows to be the driver of chemical evolution in NGC $1569$ ($\mstar=8.98$). They measured a maximum outflow-to-disc ISM metallicity ratio of $\rm Z_{out}/Z_{ISM} = 1.6$, using direct method metallicity mapping of the system. Moving to lower masses, studies have found the mass-loading factor in outflows to have a large variation \citep{chisholm2018}. On average, low-mass galaxies are thought to retain only $11\%$ of the oxygen they produce through SF \citep{mcquinn2026b}. Metal-biased outflows are likely the mechanisms keeping low-mass, XMP galaxies like Leo A ($\mstar = 6.58$) and Leo P ($\mstar=5.75$) so metal-poor; both systems agree with the LZR and MZR, exhibit a flat age-metallicity gradient, and, in the case of Leo P, have lost 95\% of their metals to outflows during previous periods of starbursts \citep{cole2007, mcquinn2015Z}. 

Galaxies that only disagree with the LZR in \autoref{fig:lzr} are likely experiencing enhanced luminosities from ongoing SF. Luminosity (M$_{B,g}$) and log(SFR) show the highest correlation ($\rho=0.87$) out of all our Spearman ranks in \autoref{fig:spear_rank}. Investigating this further we found the slope between log(SFR) and M$_{B,g}$ was $m=-1.5$, indicating that 1 dex increase in SFR corresponds to a 1.5 magnitude increase in brightness. Considering the bursty star-forming characteristics of dIrr, and large range in SFR ($\sim 5$ dex) found in our sample, this strong dependence can cause a significant increase in the scatter on the LZR. \citet{ekta2010} found that starbursts were temporarily shifting luminosities higher for blue compact galaxies when compared to non-starbursting field dIrr in their sample.

Luminosity enhancement from intense SF becomes exacerbated in the XMP regime. XMP galaxies span $\sim 5$ dex in SFR over a small range in metallicity ($\rm \Delta\oh=0.38$). This attribute, combined with their enhanced sSFR ($\sim 2.1$ dex higher median sSFR than the rest of the sample) results in XMP systems spanning $\sim10$ dex in absolute magnitude. In previous studies, enhanced luminosity from SF was found to be partly responsible for 3 XMP LZR outliers; \citet{izotov2018b,mcquinn2020,breneman2025} all found short-lived massive stars were enhancing luminosity by 1-2 magnitudes for the XMP systems $\rm J0811+4730$, Leoncino, and Leonessa, respectively. While enhanced luminosity can help explain some of the scatter on the LZR, it cannot explain all of it, and it cannot account for the scatter found on the MZR in \autoref{fig:lzr}.

Instead, dilution from inflows is considered the primary mechanism for simultaneously driving systems off the LZR and MZR. Many of the extremely gas rich XMP galaxies ($\rm \left\langle M_{HI}/M_\star \right\rangle \sim 7.4$) in the fourth row of \autoref{fig:lzr} contain systems suspected of more recent \hi\ accretion  events \citep{filho2013,boardman2026}, making their ISM highly susceptible to effects from dilution. Dilution has been found to be very effective at lowering gas-phase metallicities: \citet{stiavelli2025} found that a dilution factor of 5 lowered observed metallicities by 0.6 dex. Many systems in our sample are interacting with other dIrr galaxies; these interactions often result in the exchange of neutral gas through tidal interactions, which dilutes the measured gas-phase oxygen abundance and triggers SF \citep{peeples2009,ekta2010,filho2013,filho2015,mcquinn2020}. Interacting galaxies can have the effect of diluting each other's ISM by exchanging pristine gas from their extended \hi\ reservoirs via accretion through \hi-bridges \citep{putnam2003,pearson2016,annibali2023}. Or, for isolated systems, dilution can occur through gas from the \hi\ envelope accreting onto the stellar disk, or theoretically, through cold mode accretion from the IGM \citep{keres2005,brooks2009}.

\subsection{SFR vs.\ sSFR \& \hi\ vs.\ $\fg$}
\label{ssec:fmr_vs_hifmr}
In \autoref{ssec:projects} through \autoref{ssec:mzr_sec_dep} we showed that the MZR exhibits a stronger secondary dependence on \hi-mass than on SFR using multiple methods (Spearman rank, projection of minimum scatter, and PCA). With our first (and non-parametric) approach we found that metallicity only shares a significant correlation with $\mstar$ ($\rho=0.70$), and $\fg$ ($\rho=0.63$); metallicity correlates weakly with luminosity, \hi-mass, SFR and sSFR in \autoref{fig:spear_rank}. We explore these findings by investigating the connection between $\fg$ and $\mhistar$ and outliers on the MZR. We then move on to establish whether log(SFR) or log(sSFR) are capable of predicting outliers on the MZR.

\subsubsection{Gas-mass Fraction and \hi-to-Stellar Mass Ratio ($\fg, \rm \ M_{HI}/M_\star$)}
\label{sssec:fg}
\begin{figure}[h!]
\epsscale{1.25}
\plotone{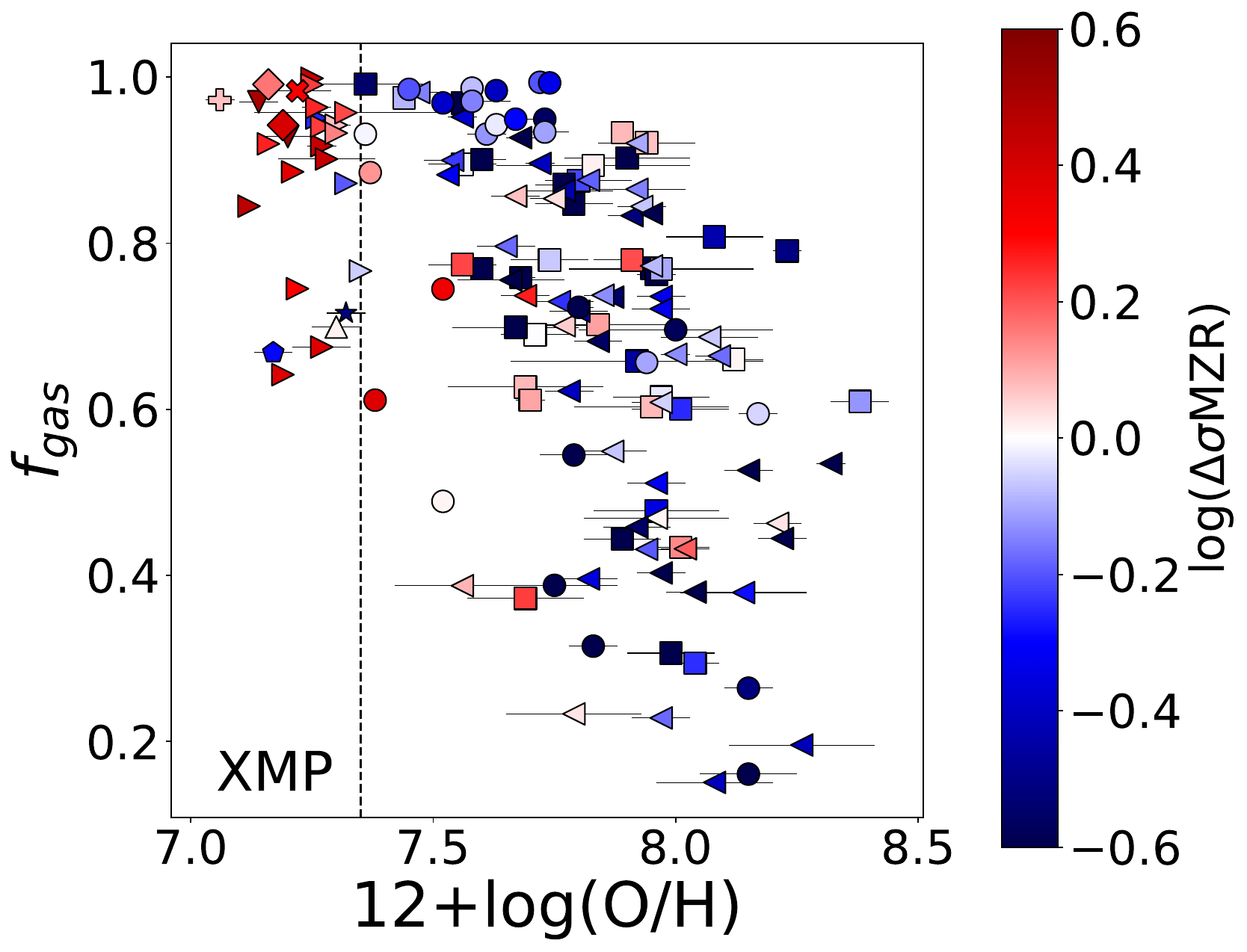}
\caption{$\fg$ vs.\ 12+log(O/H) for the sample. The colorbar here represents the log of scalar offset (in units of $\sigma$) from the \citet{berg2012} MZR, with red galaxies indicating offsets $> 1 \sigma$ above or below the MZR. The majority of extreme outliers from the MZR are extremely gas rich XMP galaxies. There is a gap in $\fg$ between XMP galaxies that are suspected of experiencing secular evolution ($\fg < 0.75$) and systems likely experiencing significant dilution from inflowing gas ($\fg > 0.75$). A steep anti-correlation exists between $\fg$ and \oh, that plateaus with galaxies nearing saturation ($\fg \sim 1.0$) in the metal-poor regime.}
\label{fig:Z_fgas}
\end{figure}

Gas mass fractions are a measure of the dominant component in a system's baryonic mass; $\fg \gtrsim 0.6$ ($\rm M_{HI}/M_\star > 1.0$) represent gas dominant, or gas rich galaxies. Gas mass fractions show a strong negative correlation with the total stellar mass of a galaxy, with low-mass galaxies being more gas-rich than more massive galaxies ($\mstar > 9.0$) \citep{bothwell2013,hughes2013,laralopez2013,jimmy2015,brown2018,catinella2018}. This is also true for our sample. \autoref{fig:Z_fgas} shows $\fg$ as a function of \oh, with offset from the MZR represented on the colorbar. We find 52\% of the low-mass galaxies in \autoref{fig:Z_fgas} have $\fg >0.75$ ($\rm M_{HI}/M_\star > 2$), with $22\%$ being saturated ($\fg > 0.93$; $\rm M_{HI}/M_\star > 10$). 

Large gas-mass fractions and low metallicity correlate with MZR offset. In \autoref{fig:Z_fgas} we see a very steep rise in $\fg$ where galaxies with $\rm \oh > 7.35$ show little offset from the MZR, and plateau at values close $\fg \sim 1.0$; 8 galaxies in this regime are offset above the MZR in \autoref{fig:lzr}, indicating a metal-rich system, relative to its stellar mass. Only two non-XMP galaxies fall $>2\sigma$ ($\rm log(\Delta \sigma MZR) > 0.3$) below the MZR. However, the majority of XMP galaxies are offset $> 2\sigma$ below their predicted metallicities. 

While anecdotal, there is observational evidence suggesting differences in chemical evolutionary pathways for XMP that agree/disagree with the MZR. In the former case, we see Leo A, Leo P, and Leonessa are three of the four XMP systems that agree with the MZR, all of which are suspected of a secular chemical evolution \citep[][respectively]{cole2007, mcquinn2015, breneman2025}. In the latter case ($\fg>0.75$), we see that IZw18, DDO 68, and SBS 0335-052 are all systems that disagree with the MZR, are merging and/or interacting with another system, and are suspected of experiencing significant dilution \citep[][respectively]{lelli2014,pustilnik2016,pustilnik2001a}.

\autoref{fig:Z_fgas} also gives us further insight into our projection of minimum scatter and PCA analysis. In \autoref{fig:lzr} we found that XMP galaxies are mainly responsible for the outliers on the MZR, and that outlier systems (on average) have a larger \hi-mass than XMP galaxies that agree with the MZR. This leads to outliers being more responsive to the $\eta_\beta$ metric compared to systems that agree with the MZR, when we minimize the scatter in \autoref{fig:pro_min_scat_hifmr}. This also leads to the \hi\ associated term in PC3 having a moderate impact on the thickness of the \hi FMR plane, where we found \hi-mass was nearly twice as capable of accounting for the scatter as SFR was, when comparing PC3 on the FMR to PC3 on the \hi FMR. Indeed, when we remove the XMP galaxies from our analysis we find that support for the FMR strengthens ($\alpha_{min}$ increases to $0.10$; $\sigma_{PC3}$ lowers to $0.46$), and support for the \hi FMR weakens ($\beta_{min}$ decreases to $0.28$; $\sigma_{PC3}$ raises to $0.44$). However, it should be noted that the concentration of saturated galaxies at higher metallicities in \autoref{fig:Z_fgas} that agree with the MZR contribute to thickening the \hi FMR plane in the same way.

\subsubsection{Star Formation (SFR, sSFR)}
Many mechanisms affect SF efficiency in a galaxy. Galaxies in general are inefficient at turning their available gas into stars, only $\sim 20\%$ for Milky Way mass galaxies at low-$z$ \citep{zhang2022}; SF efficiency is lower in lower mass systems. High-mass galaxies exhibit a more continuous SF, with flat or declining star formation histories \citep{catinella2018}. Conversely, low-mass dIrr galaxies exhibit distinct episodes of star formation, followed by periods of low SFR or quiescence \citep{mcquinn2010b}. Indeed, the smooth nature, and small dispersion of the $z=0$ SFMS for massive galaxies is driven by systems that show little deviation ($0.3$ dex) from their average SFR \citep{noeske2007}. \autoref{fig:sfms_ssfr} shows that the SFMS for our sample is poorly defined, with many systems showing a large scatter in the parameter space ($\sim 0.97$ dex). This large scatter likely stems from the bursty SF found in low-mass metal-poor systems. 
\begin{figure}[h!]
\epsscale{1.25}
\plotone{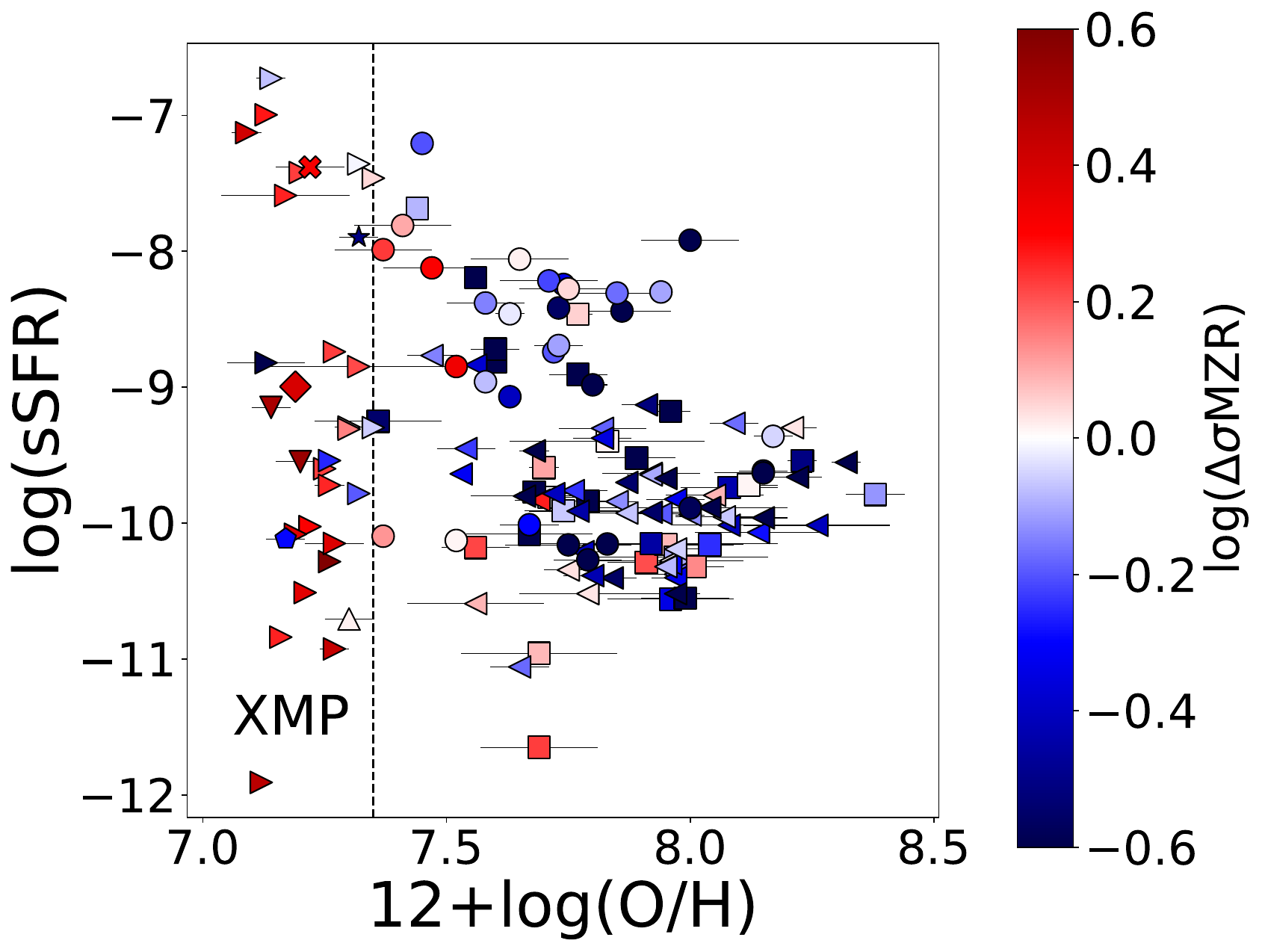}
\caption{$\rm log(sSFR)$ vs.\ \oh\ for the sample. Similar to \autoref{fig:Z_fgas} we show deviations away from the MZR on the color bar. The majority of outliers from the MZR are found in the XMP regime, although they span over $5$ dex in sSFR. There is also no separation between XMP galaxies experiencing secular evolution from those dominated by dilution. No measurable correlation is found between sSFR and metallicity.}
\label{fig:Z_ssfr}
\end{figure}

Earlier, we found sSFR shows a moderate, positive correlation with $\fg$, which has a strong, negative correlation with stellar mass, leading to the assumption that low-mass, gas rich galaxies also have high sSFR, and massive, gas poor galaxies have low sSFR \citep{bothwell2013,hughes2013,laralopez2013,jimmy2015,brown2018,catinella2018}. However, sSFR weakly correlates with stellar mass ($\rho=0.37$) in \autoref{fig:spear_rank}, which appears to contradict the previous assumption, with respect to sSFR in low-mass galaxies. An in-depth look at sSFR with respect to metallicity gives us some insight on this discrepancy. \autoref{fig:Z_ssfr} shows log(sSFR) as a function of \oh, with the deviation from the \citet{berg2012} MZR on a colorbar. We find no apparent correlation between sSFR and metallicity, confirming the weak correlation ($\rho = 0.28$) we found between the two properties in \autoref{fig:spear_rank}. We also find no discernible anti-correlation between sSFR and \oh. This is in contrast to \citet{mannucci2010} results, where a notable consequence of the FMR is that galaxies with lower sSFR are also more chemically enriched. In fact, we find that the galaxy with the lowest metallicity in \autoref{fig:Z_ssfr} also has the lowest sSFR, J0926+3343: $\rm log(sSFR) = -11.91, \ \oh = 7.12, \ \fg = 0.84$. 

Overall, we find that sSFR does not correlate with MZR offset. Unlike \autoref{fig:Z_fgas}, we find no common combination of sSFR and metallicity that can predict outliers on the MZR in \autoref{fig:Z_ssfr}. While the majority of the outliers still reside in the XMP regime, the knowledge of a system's SFR (or sSFR) gives us no additional knowledge on its physical state, i.e., whether it is experiencing preferential metal loss from outflows, or dilution from inflows. The groupings we saw in \autoref{fig:Z_fgas} where galaxies dominated by internal mechanisms (Leo A, Leo P, Leonessa) were separated from those dominated by external mechanisms (IZw18, DDO 68, SBS 0335-052, and Leoncino) do not appear in \autoref{fig:Z_ssfr}. While XMP galaxies in \autoref{fig:Z_fgas} give us potential insight into the mechanisms driving chemical evolution along the MZR, XMP galaxies in \autoref{fig:Z_ssfr} actually exhibit \textit{more} scatter than they do on the MZR in \autoref{fig:lzr}. 

The large scatter present in \autoref{fig:Z_ssfr} supports our projection of minimum scatter and PCA results from \autoref{sssec:fmr}. XMP systems in \autoref{fig:Z_ssfr} cover $\sim 5$ dex in sSFR, with extreme outliers on the MZR spread over the entire range. This characteristic in effect nullifies the $\mu_\alpha$ metric we used to try and minimize the scatter on the FMR in \autoref{fig:pro_min_scat_fmr}; the $\alpha$ value required to align XMP outliers would significantly disrupt systems with a similar sSFR that agree with the MZR. This explains the negligible value of $\rm \alpha_{min} = 0.04$ we found for $\rm Z_{gas} - \mu_\alpha$. The scatter in \autoref{fig:Z_ssfr} contributes to thickening the FMR plane in our PCA, leading to the FMR exhibiting a weaker relation than the \hi FMR.

\subsection{Effective Yields}
Effective yields are a useful metric for determining what mechanisms may be driving chemical evolution within the ISM. Combining estimates of stellar and gas mass with the gas-phase oxygen abundance measurement, we can construct a function comparable with chemical evolution models:
\begin{equation}
\label{eq:y_eff}
    y_{eff} = \frac{Z_{gas}}{\mathrm{ln}(1/\fg)}
\end{equation}
Where $Z_{gas}=12 \times \rm (O/H)$ is a proxy for the mass of metals contained in the ISM \citep{garnett2002,thuan2016}. In a simple (closed-box) model of galaxy evolution, $\yef$ equates to the true yield ($y_{true}$) value predicted by stellar evolution models. For dIrr galaxies in the nearby universe, true yield predictions give $\mathrm{log}(y_{true}) \sim -2.4$ \citep{dalcanton2007}. Observationally, effective yields rarely equate to true yields.

Comparing effective yields to gas-mass fractions can help disentangle signatures from internal and external contributions to chemical evolution. Expulsion from unenriched or enriched (metal-biased) winds,\footnote{Unenriched winds refer to winds that have the same metallicity as the ISM, whereas enriched, or metal-biased winds, have a metallicity that is greater than the ISM metallicity, as they are loaded with yields of metals from recent supernovae.} and dilution from pristine inflowing gas can all result in a lowering of a system's effective yield to sub-$y_{true}$ values. However, expulsion of unenriched winds, and dilution from pristine inflows have been found to be much more limited in their ability to lower effective yields compared to expulsion from enriched outflows. While metal-biased outflows were capable of driving effective yields down to values found in observations, unenriched outflows, and dilution from inflows were not capable of lowering yields to $\mathrm{log}(\yef) \lesssim -2.8$ \citep{dalcanton2007}. This unenriched outflow and dilution limitation allows us to make some distinctions between internal and external processes.

\begin{figure}[h!]
\epsscale{1.2}
\plotone{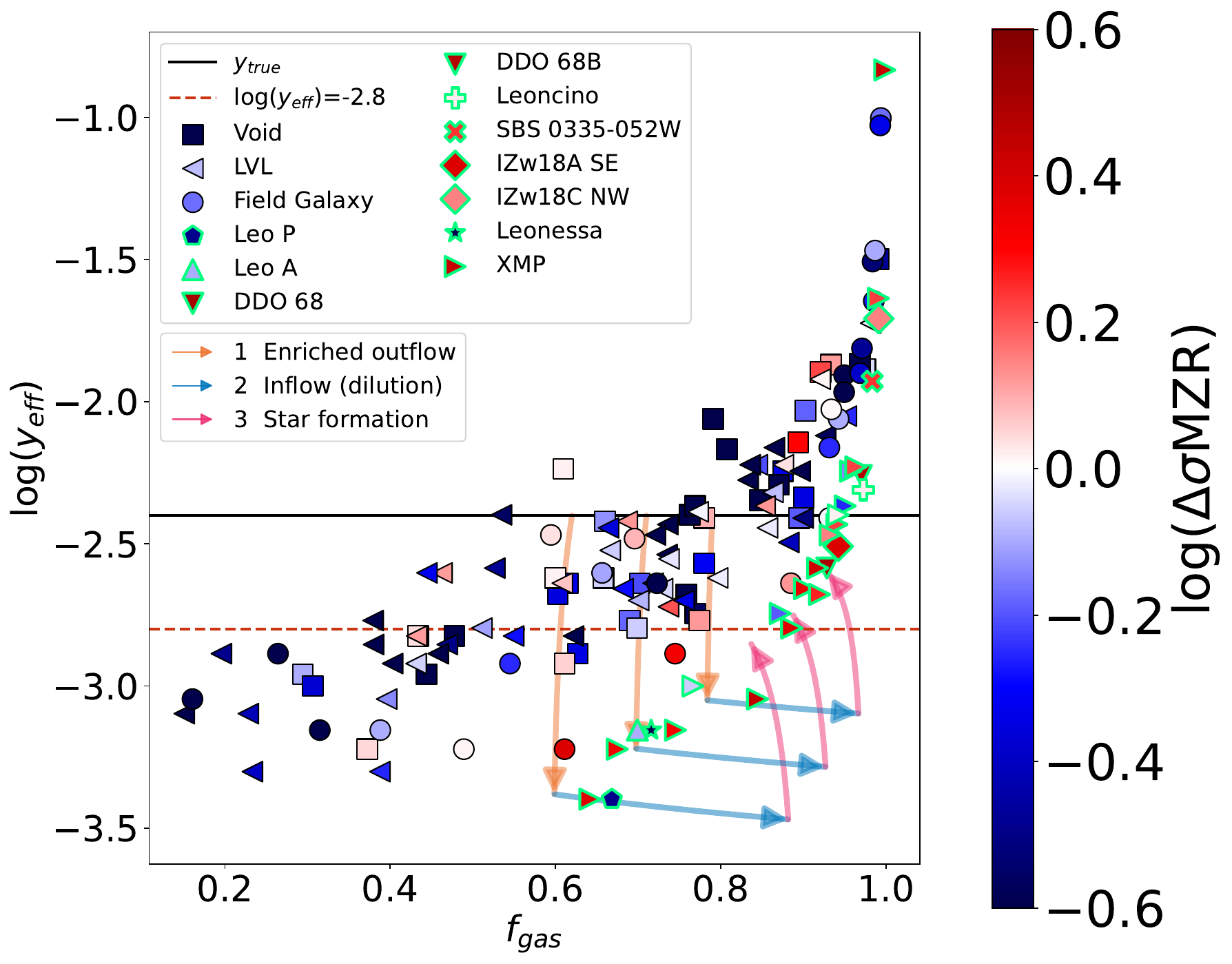}
\caption{log$(y_{eff})$ vs.\ $\fg$ for the sample. Deviations away from \citet{berg2012} MZR shown on the color bar, similar to \autoref{fig:Z_ssfr}. XMP galaxies are highlighted with green edges. The solid black line represents $\mathrm{log}(y_{true}) = -2.40$, and the dashed red line represents the dilution limit ($\mathrm{log}(\yef) = -2.80$) from pristine gas inflows. Galaxies below the dashed red line are suspected of secular evolution. All but one XMP galaxies in the dilution region disagree with the MZR, while the majority of XMP galaxies in the secular evolution regime agree with the MZR. The groups of arrows represent plausible pathways for XMP systems, with orange arrows representing movement from enriched outflows, blue arrows represent movement from pristine inflowing gas, and magenta arrows representing enrichment from stellar yields.}
\label{fig:y_eff}
\end{figure}

\autoref{fig:y_eff} shows $\yef$ as a function of $\fg$ for our sample, with separation from the MZR on the colorbar. We marked a conservative unenriched outflow and dilution limit as a horizontal dashed red line at $\mathrm{log}(\yef) = -2.8$. It is unlikely that unenriched outflows and dilution alone can account for effective yields below $\mathrm{log}(\yef) = -2.8$ in our sample, consistent with previous studies \citep{laseter2025}. Focusing on XMP galaxies (outlined in green), the grouping that we saw in \autoref{fig:Z_fgas} between galaxies undergoing secular evolution and those primarily experiencing dilution is also present in \autoref{fig:y_eff}. We find that XMP galaxies suspected of undergoing secular evolution (Leo A, Leo P, and Leonessa) have $\mathrm{log}(\yef) < -2.8$, while XMP galaxies suspected of harboring a diluted ISM fall in the range between $y_{true}$ and the dilution limit (dashed red line in \autoref{fig:y_eff}). This is consistent with the notion that the combination of being XMP and saturated coincides with being an outlier on the MZR, as the majority of XMP galaxies begin to disagree with the MZR when they obtain gas-mass fractions of $\fg \gtrsim 0.85$. It is plausible that enriched outflows (orange arrows in \autoref{fig:y_eff}) have moved XMP galaxies down to $\mathrm{log}(\yef) < -2.8$, after which inflows (blue arrows in \autoref{fig:y_eff}) then move systems to the right in \autoref{fig:y_eff} by increasing $\fg$, and then star formation triggered by the inflowing gas then raises $\yef$ (magenta arrows in \autoref{fig:y_eff}), increasing it back towards $y_{true}$ values; galaxies with $\fg \sim 1$ are extremely sensitive to current SF \citep{dalcanton2007}. We note there is a degeneracy in this plausibility where the position of all XMP galaxies below the $y_{true}$ line could be attributed to enriched outflows.

There are systems that exist \textit{above} the true yield threshold in \autoref{fig:y_eff}. From a closed-box perspective, galaxies residing in this region of the parameter space would have produced more metals than the sum of their stellar yields. While this seems implausible, it is likely a product of our assumption that infalling gas is pristine \citep{ekta2010,filho2013}. Physically interacting systems will exchange enriched ISM, which can result in enhancing the metallicity of their ISM. This characteristic is likely responsible for the separation between the relative components of IZw18 and DDO 68 in \autoref{fig:y_eff}. We know the components in these systems to be interacting, and therefore the exchange of ISM between them will not be uniformly pristine.

\subsubsection{Internal and External Efficiencies}
Galactic morphology shifts from a predominantly symmetric disk to a predominantly irregular disk in the low-mass regime. We find very few galaxies in our sample exhibit any disk-like morphology when inspecting SDSS imagery (see \autoref{fig:SDSS_gbt_images} and \autoref{fig:appen_gbt_images}). \citet{maddox2015} found that the shift from predominantly disk-like to predominantly irregular occurred around the same mass as the break in the atomic gas sequence ($\rm \mstar \sim 9.0$; \autoref{fig:atom_gas}). Irregular galaxies are known to have less dense ISM than what is found in the stellar disks of massive spiral galaxies. This lower density environment makes SF less efficient, and is likely a contributor to the bursty/quiescent SF cycles observed in low mass systems, hence the shallower slope for low-mass galaxies in \autoref{fig:atom_gas}.

Another attribute of low mass galaxies is their shallow potential well, which results in galaxies having lower rotational velocities, allowing for more efficient accretion and expulsion of gas from the ISM. \citet{maddox2015,scholte2024} found the transitional mass in their studies to correlate with the critical rotational velocity threshold ($\rm v_{crit}=v_{rot}=100 \, km \, s^{-1}$) between efficient and inefficient accretion. Below this threshold neutral gas from the \hi\ reservoir is capable of coalescing onto the star-forming disk through a cold-mode accretion. Above the $\rm v_{rot} = v_{crit}$ threshold, accreting gas is shock-heated during accretion (i.e., hot-mode accretion). This implies that chemical evolution pathways in low-mass systems are likely dominated by gas content instead of SF, thus supporting an \hi FMR in the low-mass regime. 

Many of the systems in our sample (including all but one of our GBT targets, see \autoref{tab:gbt_targ_dat}) exhibit a Gaussian shape in their 21cm emission profiles, and most of them have FWHM values of $\rm \lesssim 100 \, km \, s^{-1}$, which is consistent with profiles and FWHM values from observations presented in previous studies for similar systems \citep{filho2013,thuan2016}. These attributes combined with their position on the atomic gas sequence (\autoref{fig:atom_gas}) provide preliminary evidence that many systems in our sample possibly fit this classification where they are efficient at accreting and expelling gas, but inefficient at creating stars. However, 1-D FWHM velocities measured from single-dish observations are not a direct measure of rotational velocity within a system; having a $\rm FWHM < 100 \, km\, s^{-1}$ merely indicates that the total line-of-sight rotational velocity spread is small. Determining the angle of inclination, or spatially mapping the atomic gas kinematics for systems in our sample would provide deeper insight on whether or not these galaxies are efficient at exchanging gas with their environment.

Despite being gas rich, SF is an inefficient process in low-mass galaxies \citep{shepley2026}. While inflows/outflows are quite efficient in low-mass metal-poor galaxies, these systems do not harbor environments in their ISM that are ideal for SF. Depletion timescales ($\rm \tau = M_{HI}/SFR$) for gas-rich, low-mass field dIrr galaxies have been found to be $20$ Gyr \citep{vanzee2001,roychowdhury2014}. We investigated the depletion timescales for our sample, finding a similar trend where most of our systems exhibited values greater than a Hubble time ($\rm \tau > 13.8 \, Gyr$). $32\%$ of our sample has depletion times smaller than a Hubble time, and only $11\%$ of XMP galaxies exhibit this characteristic. We also find that there is small negative dependence found between $\tau$ and \oh, where XMP galaxies are exceptionally inefficient at creating stars. This result diverges from multiple studies that found depletion timescales to be relatively constant across all observed metallicity ranges \citep{schiminorvich2010,hunt2015,filho2016,thuan2016}.

\section{Conclusion}
\label{sec:con}
To investigate chemical evolution pathways in the low-mass metal-poor regime, we have compiled a sample of galaxies from the literature, combined with recently obtained L-band and optical spectral observations for a representative sub-set of outliers on the MZR. Our final sample of 187 galaxies span a large range in all property values relevant to investigating the FMR and \hi FMR: $\sim 1.4$ dex in metallicity; 10 magnitudes in luminosity; $\sim 4.3$ dex in stellar mass; $\sim 4.2$ dex in \hi\ mass; $\sim 5$ dex in SFR. From this analysis we conclude the following for our sample:
\begin{itemize}
    \item The growing population of observed XMP galaxies have a significant affect on interpreting chemical evolution pathways in low-mass systems. While they are defined by their lack of oxygen abundances, XMP galaxies are also extreme with respect to gas content (extremely gas-rich), dispersion (existing over a large spread in luminosity and stellar mass), and SF (systems with $\rm \oh < 7.35$ cover the largest range in sSFR). XMP systems offer the largest support for the \hi FMR in the low-mass regime.
    \item We do not find a significant correlation between luminosity and metallicity for our sample in \autoref{fig:lzr}. The slope of the LZR completely flattens for our sample due to the influence of extreme outliers in the XMP regime.
    \item An MZR consistent with prior studies is observed in \autoref{fig:lzr}. The MZR agrees with \citet{berg2012}, and \citet{scholte2026}. We find a flatter slope than \citet{berg2012}, and similarly to the LZR, this is due to extreme outliers in the XMP regime.
    \item The SFMS is poorly defined. A large scatter is observed in metal-poor and XMP galaxies on \autoref{fig:sfms_ssfr}, where large ranges in sSFR cause systems to deviate from the SFMS, resulting in a high dispersion ($\sim 0.97$ dex); lower-mass systems show a large variability in both SFR and sSFR.
    \item \hi-mass shows a tight correlation with stellar mass. With the exception of a few outliers, galaxies in \autoref{fig:mhi_mstr} do not deviate far from the plotted trends. We found a much lower dispersion in \autoref{fig:mhi_mstr} ($\sim 0.54$ dex) than we did for the SFMS. 
    \item We do not find a secondary dependence of metallicity on SFR. Evidence for the FMR in our sample is nearly non-existent. We found that SFR and sSFR correlated weakly with metallicity in \autoref{fig:spear_rank}. We also found SFR showed a negligible ability to minimize the scatter on the MZR in \autoref{fig:pro_min_scat_fmr}, with an $\rm \alpha_{min} = 0.04$. And, while we found that the FMR could be modeled as a plane using PCA, the thickness of the plane indicated a weak to moderate relation.
    \item We do find a moderate secondary dependence of metallicity on \hi-mass. Our sample shows evidence in support of the \hi FMR. We found that \hi-mass correlates weakly, but gas-mass fraction and \hi-to-stellar mass ratios correlate strongly with metallicity. We also found \hi-mass was capable of minimizing scatter on the MZR in \autoref{fig:pro_min_scat_hifmr}, and our $\rm \beta_{min} = 0.36$ agreed well with previous findings. We also found that the \hi FMR could be modeled as a plane using PCA, and that the thickness of our plane indicated a stronger relation than we found for the FMR.
    \item Gas-mass fractions strongly anti-correlate with metallicity, but sSFR only weakly anti-correlates with metallicity. This result is apparent in the XMP regime: XMP galaxies span 2 dex in $\mhistar$, but $>5$ dex in sSFR.
    \item Gas mass fractions ($\fg, \ \mhistar$) are a better tracer than SF (log(SFR), log(sSFR)) for XMP outliers on the LZR and MZR, where XMP galaxies spread over $5.5$ dex sSFR and only $\sim 2$ dex in $\mhistar$. Counterintuitively, it is $\fg$ that is more capable of predicting whether a galaxy will be an outlier on the LZR than SFR or sSFR. While XMP outliers on the LZR showed a large range in SFR values, they showed very little range in $\fg$, where a majority exhibited extremely gas rich ($\fg > 0.75$), or saturated ($\fg \sim 1.0$) characteristics. This adds to other evidence that chemical evolution in these systems is regulated more by their gas content than their SF.
    \item Star formation efficiency is very low. We find that $68\%$ of our sample exhibits gas depletion times greater than a Hubble time. 
\end{itemize}

From these conclusions we infer that in the low-mass, metal-poor regime, gas content is a stronger regulator of chemical evolution through the \hi FMR than SF is through the FMR. We find preliminary evidence supporting a physical interpretation where low-mass, low-metallicity galaxies likely follow a chemical evolution pathway where their shallow potential wells, and velocity dispersion dominated dynamics make a recipe for allowing efficient outflow events fueled by stellar feedback from periods of strong star bursts, they also experience efficient inflows of pristine gas through cold-mode accretion events. These attributes are combined with irregular and under-dense morphologies that lead to inefficient star formation resulting in prolonged periods of quiescence between intense star forming epochs. Future studies investigating inflows and outflows through ISM kinematics, star formation histories through resolved stellar observations, and environmental characteristics in the XMP regime will give further insight on the role these systems play in galactic chemical evolution.

\section{Acknowledgments}
This research has made use of the VizieR catalog access tool, CDS, Strasbourg, France (DOI: 10.26093/cds/vizier). It has made use of the NASA/IPAC Extragalactic Database, which is funded by the National Aeronautics and Space Administration and operated by the California Institute of Technology. We would like to acknowledge and pay our respects to the Carrizo \& Comecrudo, Coahuiltecan, Caddo, Tonkawa, Comanche, Lipan Apache, Alabama-Coushatta, Kickapoo, Tigua Pueblo, and all the American Indian and Indigenous Peoples and communities who have been or have become a part of these lands and territories in Texas, here on Turtle Island. The National Radio Astronomy Observatory and Green Bank Observatory are facilities of the U.S. National Science Foundation operated under cooperative agreement by Associated Universities, Inc. This research has made use of NASA's Astrophysics Data System Bibliographic Services. This research used NASA's Astrophysics Data System and the arXiv preprint server.

\appendix

\section{GBT \& HJST observations}
\label{app:gbt_hjst}
\begin{figure*}[!htb]
\epsscale{0.9}
\plotone{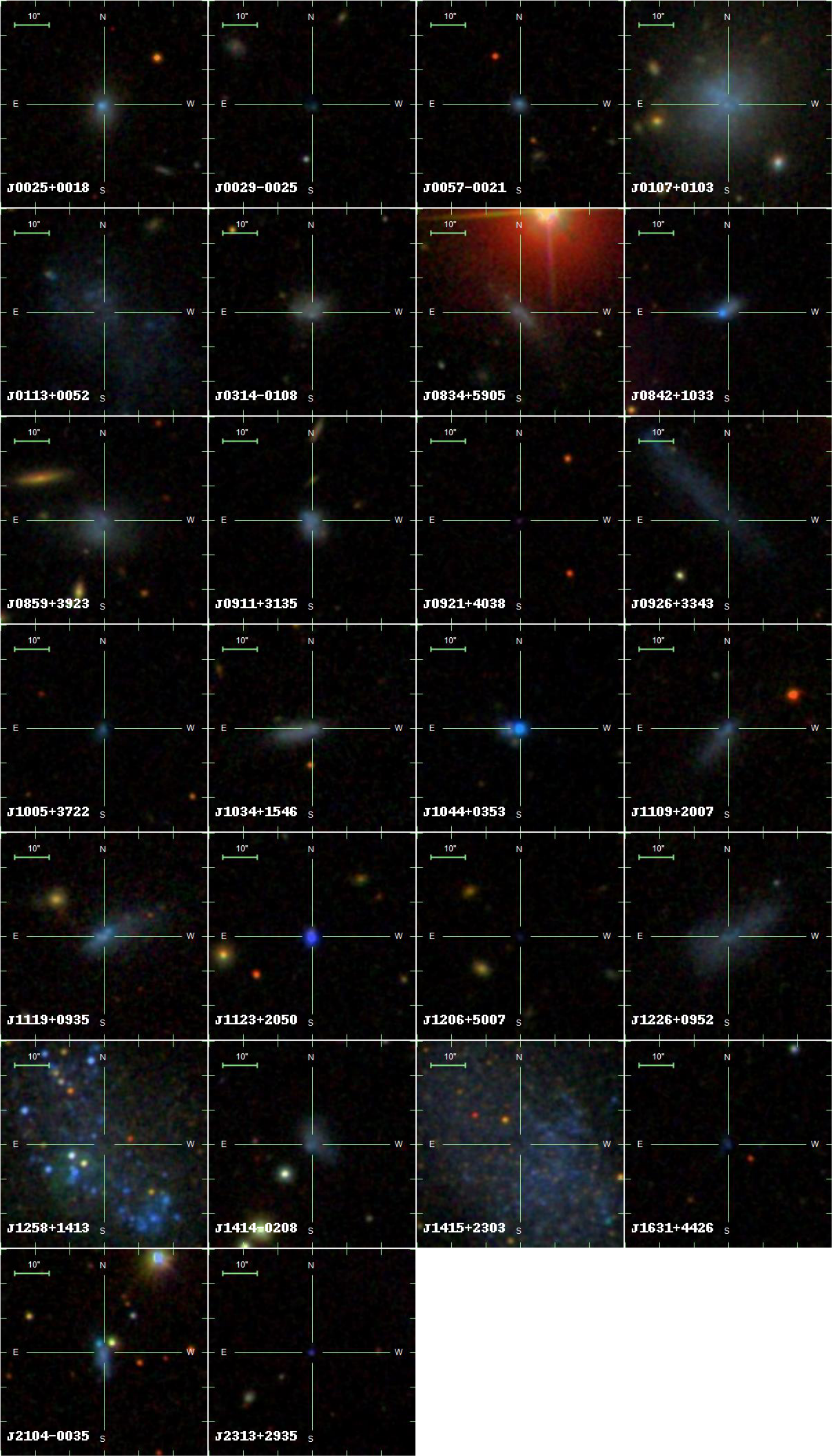}
\caption{SDSS and DES imaging for the remaining GBT and HJST targets.}
\label{fig:appen_gbt_images}
\end{figure*}

Here we present the remaining images and spectra for the GBT and HJST targets (not shown in \autoref{fig:SDSS_gbt_images}). In \autoref{fig:appen_gbt_images} we show the SDSS (and Panstarrs) images for all GBT and HJST targets. The majority of the galaxies in \autoref{fig:appen_gbt_images} have an irregular morphology, and appear as compact blue objects with some systems harboring diffuse emission extending out to further radii. Several galaxies display a cometary like structure, while other systems have a more clumpy structure with disjointed components displaying varying degrees of SF.

\subsection{GBT Targets}
\label{app_sec:gbt}
\begin{figure*}[!htb]
\epsscale{1.1}
\plotone{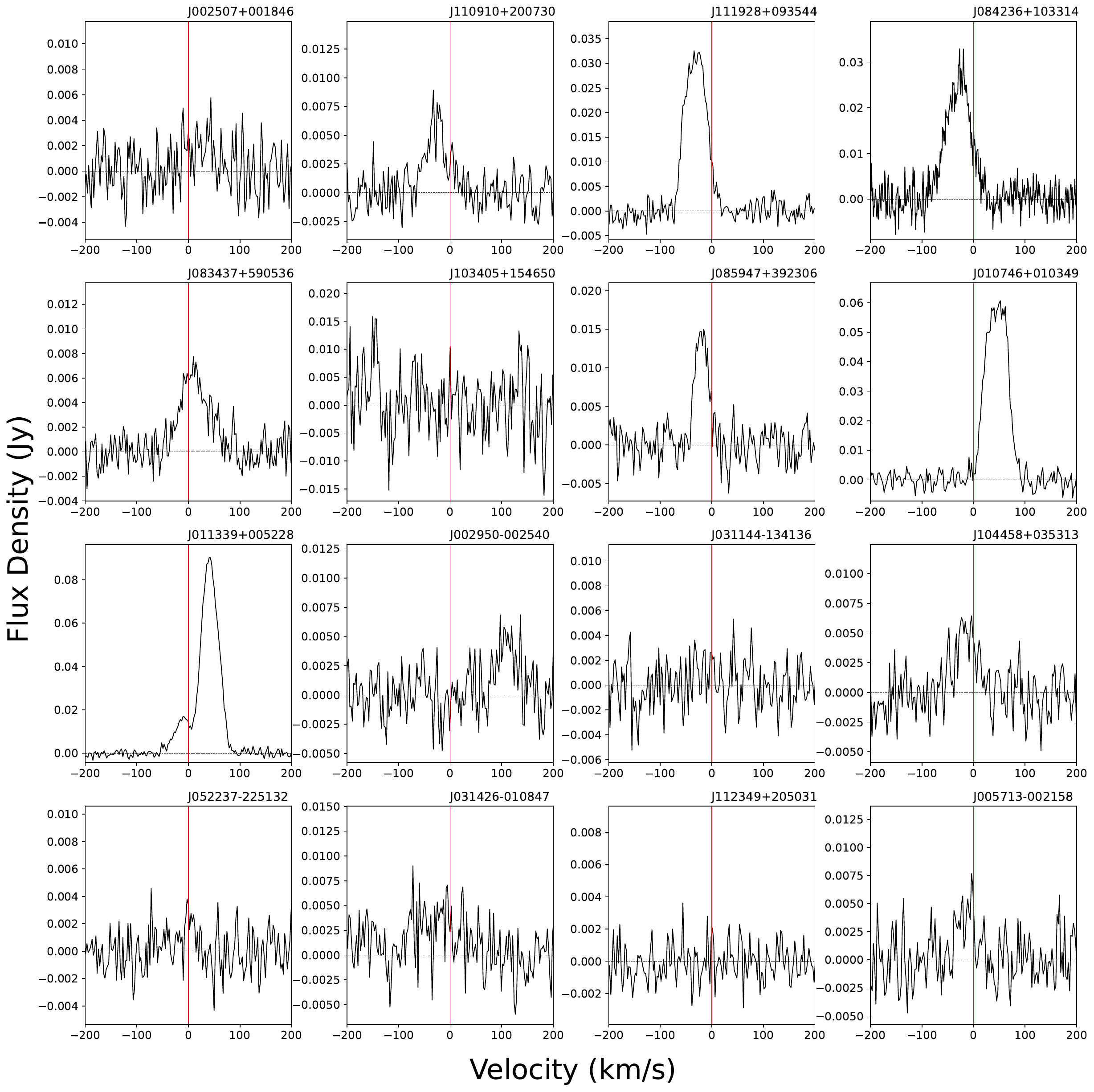}
\caption{Spectroscopic data for the remaining 16 GBT targets.}
\label{fig:appen_gbt_spec}
\end{figure*}

\autoref{fig:appen_gbt_spec} shows the remaining GBT spectra. As stated in \autoref{ssec:GBT_samp} the majority of the spectra exhibit sharp Gaussian features, with relatively low ($\rm FWHM < 100 \, km \, s^{-1}$) line-of-sight velocity dispersion. The average FWHM for the 21cm lines in our sample is $\rm \left\langle FWHM \right\rangle = 56.49 \ km \, s^{-1}$. We report $3\sigma$ upper-limits for three of our targets (J0025+0018, J0311-1341, and J1123+2050). Only one target, J0113+0052 exhibits a double-horn-like emission profile, although the flux amplitude is asymmetric and dominated by the receding component of the profile. This system was previously observed by \citet{filho2013} using the Effelsberg Telescope. They measured an integrated flux value of $\rm 5.76 \, Jy \, km \, s^{-1}$, with a $5 \sigma$ uncertainty of $\rm0.7 \, Jy \, km \, s^{-1}$. Our 21cm integrated flux measurement of $\rm 5.17 \, Jy\, km \, s^{-1}$ agrees within the uncertainty of the \citet{filho2013} measurement. 

Some of our GBT targets were captured in previous targeted studies. J085946+392305, J104458+035313, and J111928+093544 single-dish L-band observations were reported in \citet{thuan2016}. We found that our 21cm integrated flux measurements for J104458+035313, and J111928+093544 were identical to values reported in \citet{thuan2016}. However, we found that our $\rm S_{HI}$ value for J085946+392305 ($\rm S_{HI} = 0.56 \, Jy \, km \, s^{-1}$) differed from that reported in \citet[][$\rm S_{HI} = 0.81 \, Jy \, km \, s^{-1}$]{thuan2016}. Although these values agree within a $5 \sigma$ uncertainty they do not match as closely as the other two systems, and the cause of the difference is unclear.

\subsection{HJST Targets}
\label{app_sec:hjst}
\begin{figure*}[!htb]
\epsscale{1.1}
\plotone{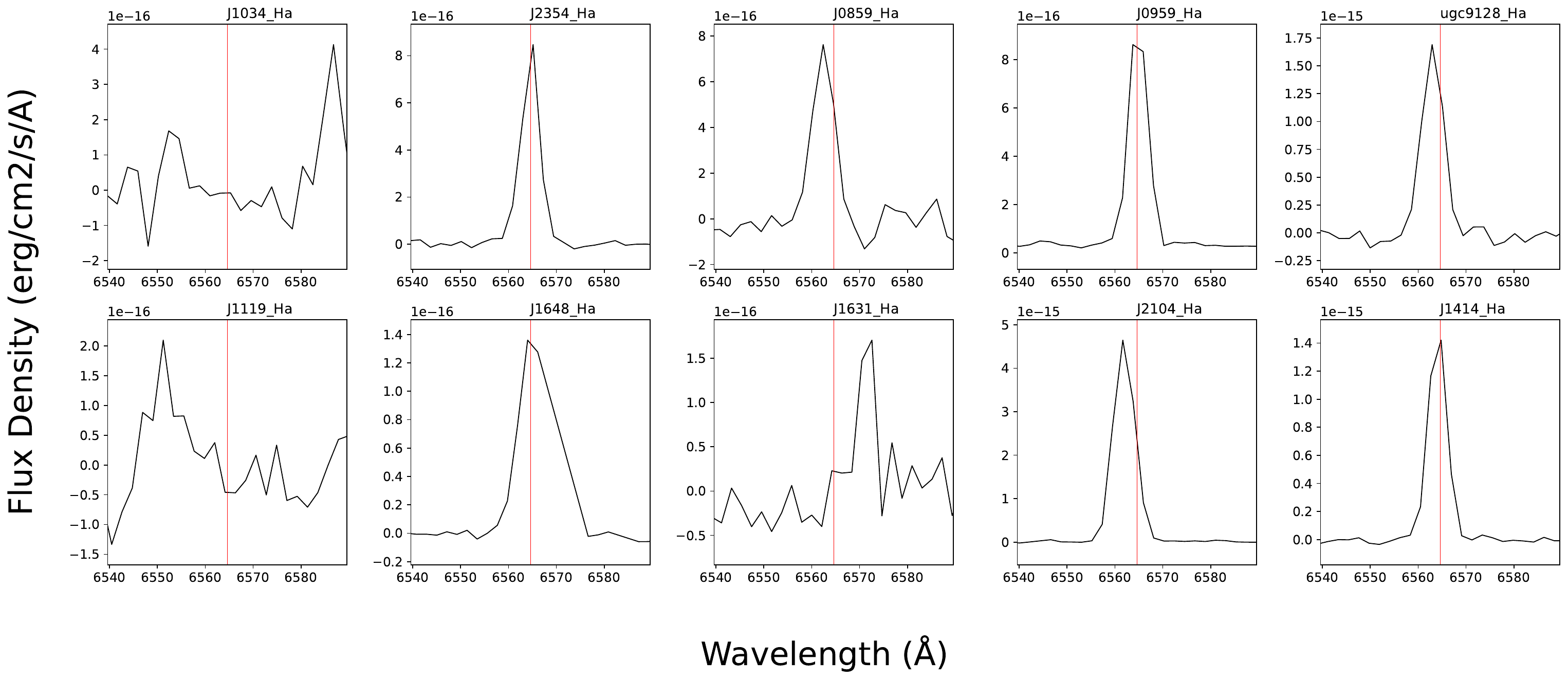}
\caption{Spectroscopic data for the remaining HJST targets.}
\label{fig:appen_hjst_spec}
\end{figure*}

The remaining HJST target spectra are shown in \autoref{fig:appen_hjst_spec}, while those for J0025+0018, J0029-0025, J0057-0021, and J0107+0103 were shown in the main text in \autoref{fig:SDSS_gbt_images}. We reduced the HJST spectra using \texttt{Antigen}, as described in \autoref{ssec:HJST_reduce}. For galaxies where both H$\alpha$ and H$\beta$ are detected in the HJST observations, we used the ratio of these lines to estimate the dust extinction E(B-V) to reddening-correct the measured H$\alpha$ flux before calculating a SFR. When H$\beta$ was not detected, we used a literature value of E(B-V) for the galaxy or measured it from the SDSS spectra when available.

For J2313+2935, H$\alpha$ emission was not confidently detected in the HJST observations, so we calculated F(H$_\alpha$) and the corresponding SFR as an upper limit rather than a detection.

The H$\alpha$ observation for J1648+4840 was near the red limit of the VIRUS-P grating setup for that night of observing, leading to the fall-off in signal to the right of the line. We were still able to fit a Gaussian profile to the detected emission, however, to estimate the line flux.

\bibliography{bib}

\end{document}